\documentclass[aps,twocolumn,showpacs,prl,groupedaddress,superscriptaddress,nofootinbib,longbibliography]{revtex4-2}
\usepackage{graphicx,amsmath,amssymb,amsbsy,subfigure,hyperref,bbm,times,txfonts}
\usepackage{color}
\usepackage{graphicx}
\usepackage{epstopdf}
\usepackage{amsmath}
\usepackage[marginal]{footmisc}
\usepackage{makecell}

\providecommand{\openone}{\leavevmode\hbox{\small1\kern-3.8pt\normalsize1}}
\hypersetup{
	colorlinks,%
	citecolor=blue,%
	linkcolor=blue,%
	urlcolor=blue
}

\makeatletter

\newcommand{\Rmnum}[1]{\expandafter\@slowromancap\romannumeral #1@}

\makeatother

\begin{document}

\title{Parity-Resolved Magnetoconductive Readout of Phonon Angular Momentum}
\author{Xuan Liu}
\affiliation{School of Physics and Physical Engineering, Qufu Normal University, 273165, Qufu, China}
\author{Shijie Xie}
\affiliation{School of Physics, State Key Laboratory of Crystal Materials, Shandong University, Jinan 250100, China}
\author{Ning Hao}
\affiliation{Anhui Province Key Laboratory of Low-Energy Quantum Materials and Devices, High Magnetic Field Laboratory, HFIPS, Chinese Academy of Sciences, Hefei, Anhui 230031, China}
\author{Jun Zhou}
\affiliation{School of Physics and Technology, Nanjing Normal University, Nanjing 210023, China}
\author{Ping Zhang}
\affiliation{School of Physics and Physical Engineering, Qufu Normal University, 273165, Qufu, China}
\affiliation{Beijing Computational Science Research Center, Beijing 100084, China}
\author{Jiyong Fu}
\thanks{yongjf@qfnu.edu.cn}
\affiliation{School of Physics and Physical Engineering, Qufu Normal University, 273165, Qufu, China}

\begin{abstract}
  Despite recent advances in probing phonon angular momentum (PAM), its quantitative electrical readout remains challenging.
Here, we theoretically demonstrate a \emph{parity-resolved} magnetoconductive readout of PAM in a chiral/magnetic current-in-plane device.
Through spin--phonon coupling, PAM modifies the spin and directional selectivity of interfacial charge exchange, thereby modulating electronic transport in the magnetic layer.
Parity resolution under independent reversals of magnetization and PAM isolates a \emph{doubly odd} conductance component that is \emph{bilinear} in PAM and magnetic exchange splitting within a finite operating range.
This bilinear relation enables quantitative determination of PAM through calibration against a reference phonon state,
without prior knowledge of the response coefficient.
The readout sensitivity is tunable via bias voltage, while the bilinear operating regime remains robust against variations in bias, interfacial coupling, and phonon-induced  electronic energy shifts and broadening. Our findings establish a quantitative link between PAM and magnetoconductance, opening a route toward electrical sensing of angular momentum carried by lattice vibrations.
\end{abstract}

\maketitle
\textit{Introduction}---Phonon angular momentum (PAM) provides a dynamical degree of freedom for transporting angular momentum and mediating its exchange between lattice and electronic subsystems~\cite{PhysRevLett.112.085503,juraschek2025chiral}.
Analogous in form to spin--orbit coupling (SOC),
an effective spin--phonon (s--ph) coupling links PAM
to electronic spin~\cite{Chen2026OAM,PhysRevLett.95.155901,PhysRevLett.96.155901,PhysRevLett.132.096702,PhysRevResearch.4.013129,kishine2026inverse},
 enabling spin and magnetization control  through lattice dynamics~\cite{kim2023chiral,basini2024terahertz,sciadv.abm4005,davies2024phononic,adma.75389,sasaki2021magnetization}.
Moreover, PAM can be transferred to electronic spin and orbital degrees of freedom~\cite{PhysRevLett.132.056302,PhysRevLett.132.236201,Chen2026OAM,nabei2026orbital,kr19-7s6q,Qin2025Barnett}, opening new possibilities for phonon-mediated information transport and transduction~\cite{SUN20261}.

Circularly polarized Raman scattering~\cite{PhysRevLett.134.196906,ishito2023truly}
and inelastic X-ray scattering~\cite{ueda2023chiral,5cks-j4ht}
have enabled the experimental identification of chiral phonon modes.
The net PAM, however, depends not only on the intrinsic
angular momenta of individual phonon modes but also
on their populations.
Recent studies have provided experimental access to PAM
through phonon-induced magnetic responses~\cite{science2023,wang2026chiralphononmagnetism},
mechanical torque~\cite{zhang2025measurement},
and ultrafast lattice dynamics~\cite{minakova2026observation,mankowsky2026quantifying}.
Harnessing PAM as an information-bearing degree of
freedom requires its transduction into a quantitatively
interpretable electrical signal~\cite{Yaniv2026Hall}.
Despite extensive studies of chirality-induced spin
selectivity~\cite{adma.202523675,Mind.0244306,annurev-physchem-083122-125320,science.1199339,science.283.5403.814,10.1039/d5nr04557f,evers2022theory,liu2021chirality,PhysRevLett.108.218102},
its interplay with PAM~\cite{nuomin2026current,acharya2026current,zhang2026additive},
and chirality-dependent transport in chiral/magnetic
heterostructures~\cite{10.1021/jacs.2c00496,PhysRevB.110.205422},
the quantitative electrical readout of PAM remains
an open challenge.

\begin{figure}
  \includegraphics[width=\columnwidth]{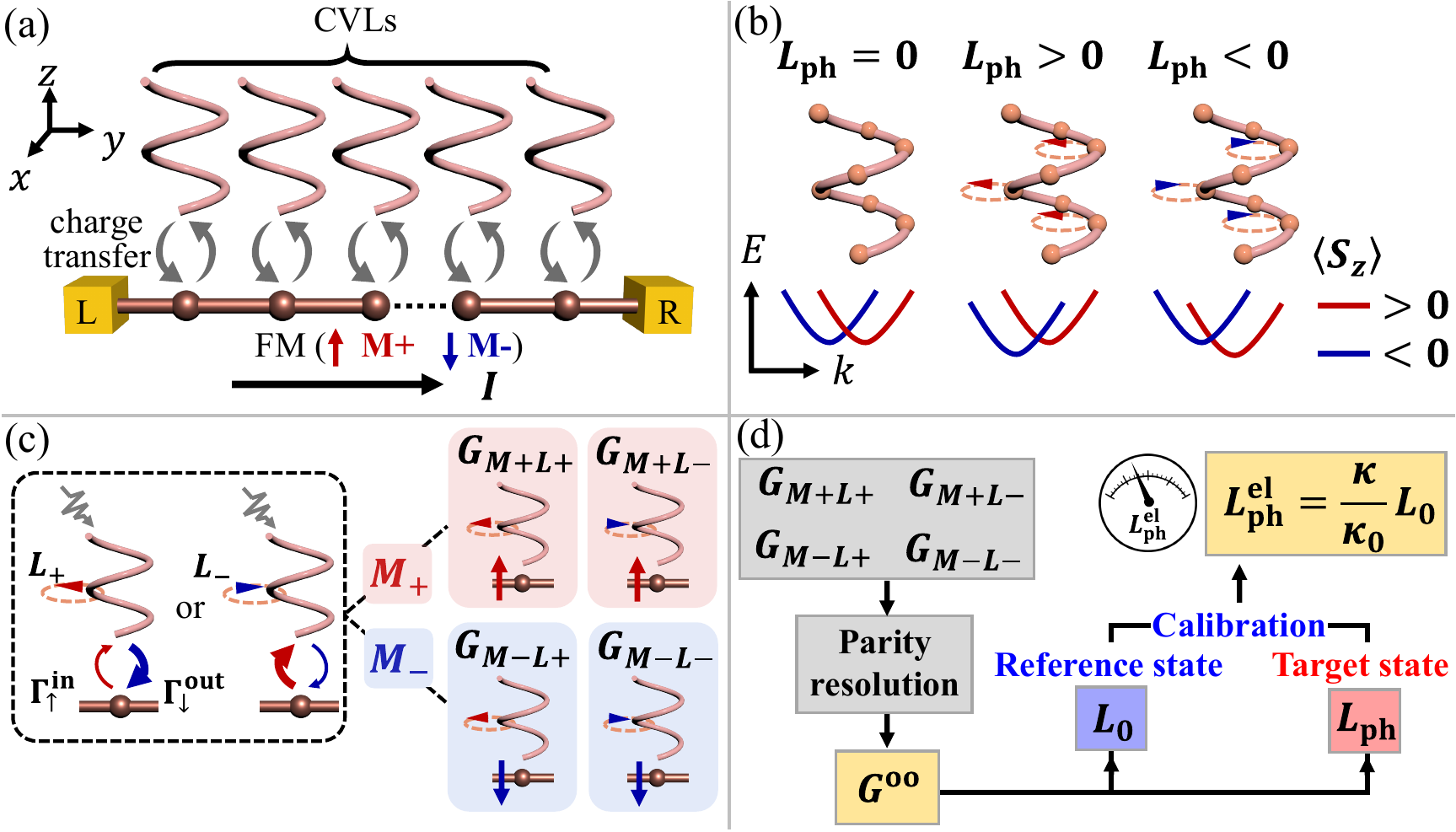}
  \caption{(a) Current-in-plane device consisting of an FM layer
connected to two leads (L and R) and coupled to CVLs.
Gray arrows indicate interfacial charge exchange.
(b) SOC-split bands for $L_\mathrm{ph}=0$, $>0$, and $<0$.
Red (blue) denotes positive (negative) spin expectation
values along $z$.
(c) Spin- and direction-selective interfacial charge exchange
(left) and four conductance configurations (right) under
independent reversals of magnetization ($M\pm$) and PAM ($L\pm$).
Red (blue) curved arrows denote spin-up (down) electron transfer,
with thickness indicating the transfer rate.
Vertical (circular) arrows indicate magnetization (PAM) directions.
(d) Parity-resolved PAM readout.}
  \label{fig1}
\end{figure}
\begin{figure}
  \includegraphics[width=\columnwidth]{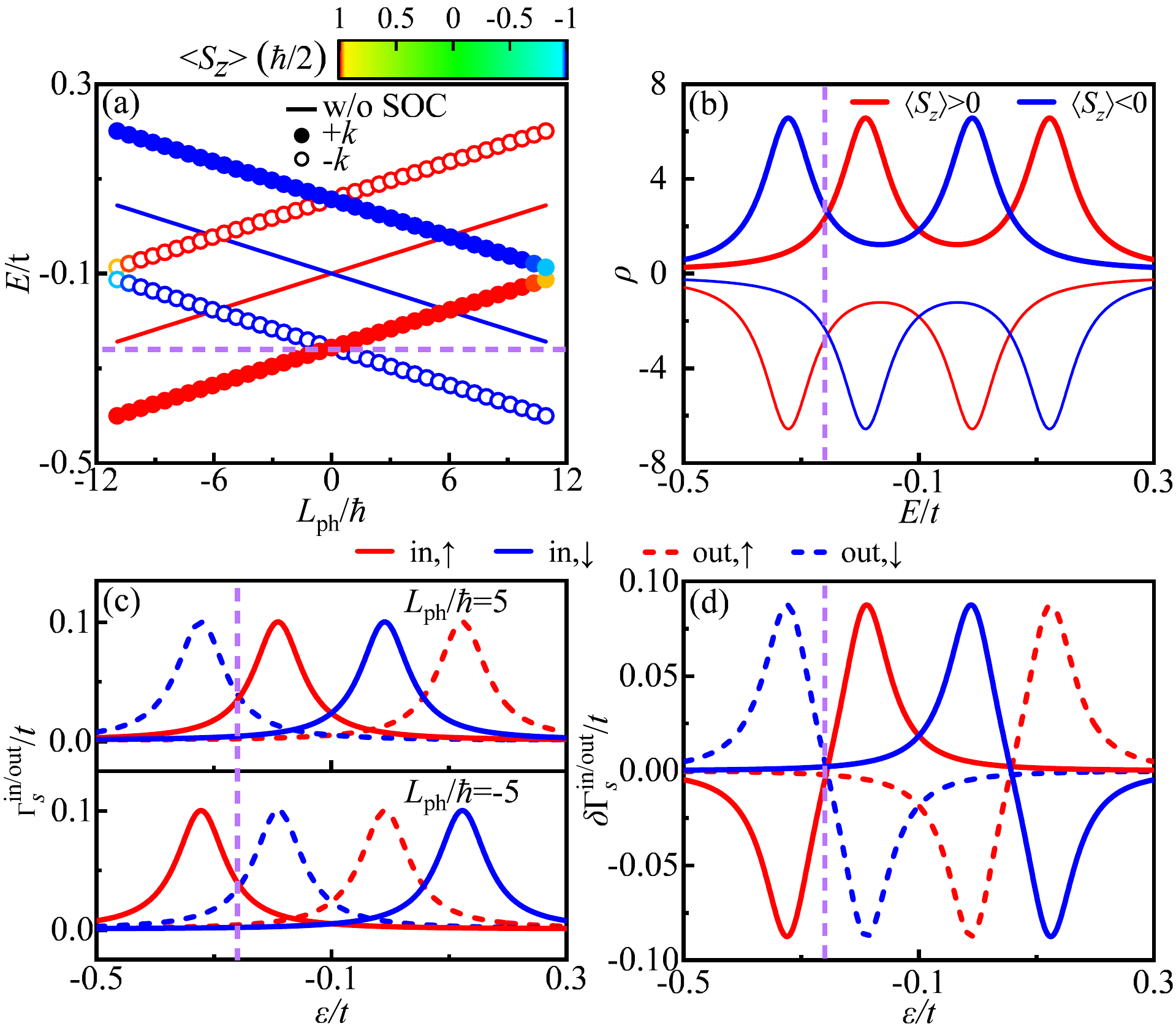}
\caption{
(a) Four eigenlevels of $H^\mathrm{CVL}_\mathrm{eff}$ near
$\varepsilon_\mathrm{F}$ versus $L_\mathrm{ph}$.
Filled (open) circles denote $k=+(-)(\pi/c-4\pi/Nc)$,
with colors indicating spin expectation values along $z$.
Solid lines show the results without SOC.
(b) Spin-resolved DOS of the four levels in (a) for
$L_\mathrm{ph}=\pm5\hbar$, plotted with positive and
negative values, respectively.
(c) Spin- and direction-resolved linewidth functions
$\Gamma_s^\mathrm{in/out}$ for $L_\mathrm{ph}=\pm5\hbar$.
(d) Linewidth differences
$\delta\Gamma_s^\mathrm{in/out}
=\Gamma_s^\mathrm{in/out}(5\hbar)
-\Gamma_s^\mathrm{in/out}(-5\hbar)$.
In (c) and (d), solid (dashed) lines denote electron
transfer into (out of) the CVLs.
Purple dashed lines mark $\varepsilon_\mathrm{F}$.
The effective s--ph coupling is enhanced by a
factor of $10^3$ solely for visualizing spectral changes.
}
\label{fig2}
\end{figure}
\begin{figure}
  \includegraphics[width=\columnwidth]{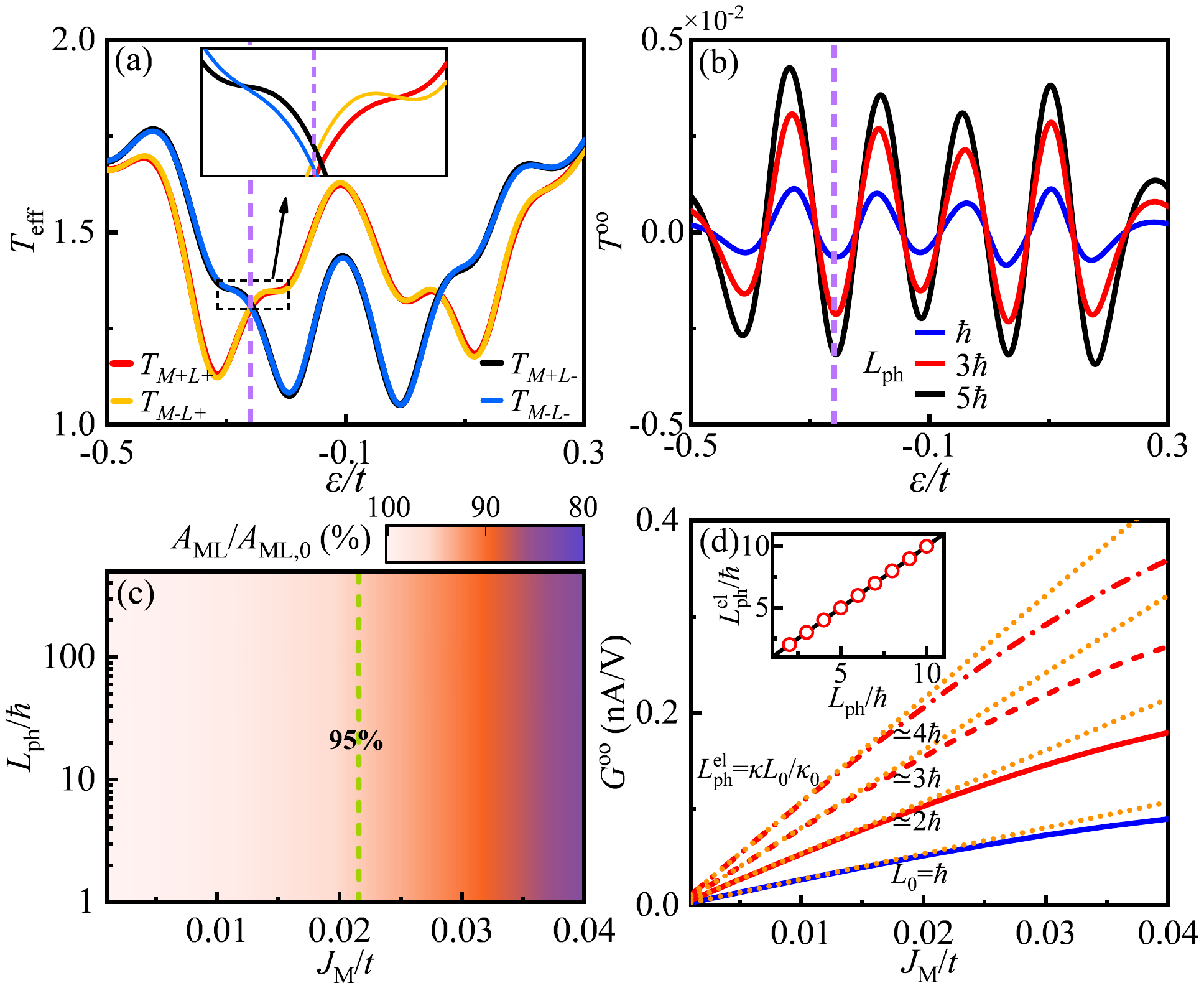}
\caption{
(a) Effective transmission $T_\mathrm{eff}$ for four
magnetization ($M\pm$) and PAM ($L\pm$) configurations.
Inset: enlarged view near $\varepsilon_\mathrm{F}$.
(b) Doubly odd transmission $T^\mathrm{oo}$ for different
$L_\mathrm{ph}$.
In (a) and (b), purple dashed lines mark $\varepsilon_\mathrm{F}$,
and the effective s--ph coupling is scaled up by $10^3$ solely
for visibility.
(c) $A_\mathrm{ML}/A_{\mathrm{ML},0}$ versus
$J_\mathrm{M}/t$ and $L_\mathrm{ph}/\hbar$,
with $A_{\mathrm{ML},0}$ evaluated at $J_\mathrm{M}/t=0.001$
and $L_\mathrm{ph}=\hbar$.
The green dashed 95\% contour bounds our bilinear regime.
(d) $G^\mathrm{oo}$ versus $J_\mathrm{M}/t$ for reference
($L_0=\hbar$, blue) and target (red) phonon states.
Orange dotted lines are linear extrapolations from the
bilinear regime.
Inset: electrically read out PAM $L_\mathrm{ph}^\mathrm{el}$
(symbols) versus input $L_\mathrm{ph}$ (solid line: ideal readout).
}
  \label{fig3}
\end{figure}
\begin{figure}
  \includegraphics[width=\columnwidth]{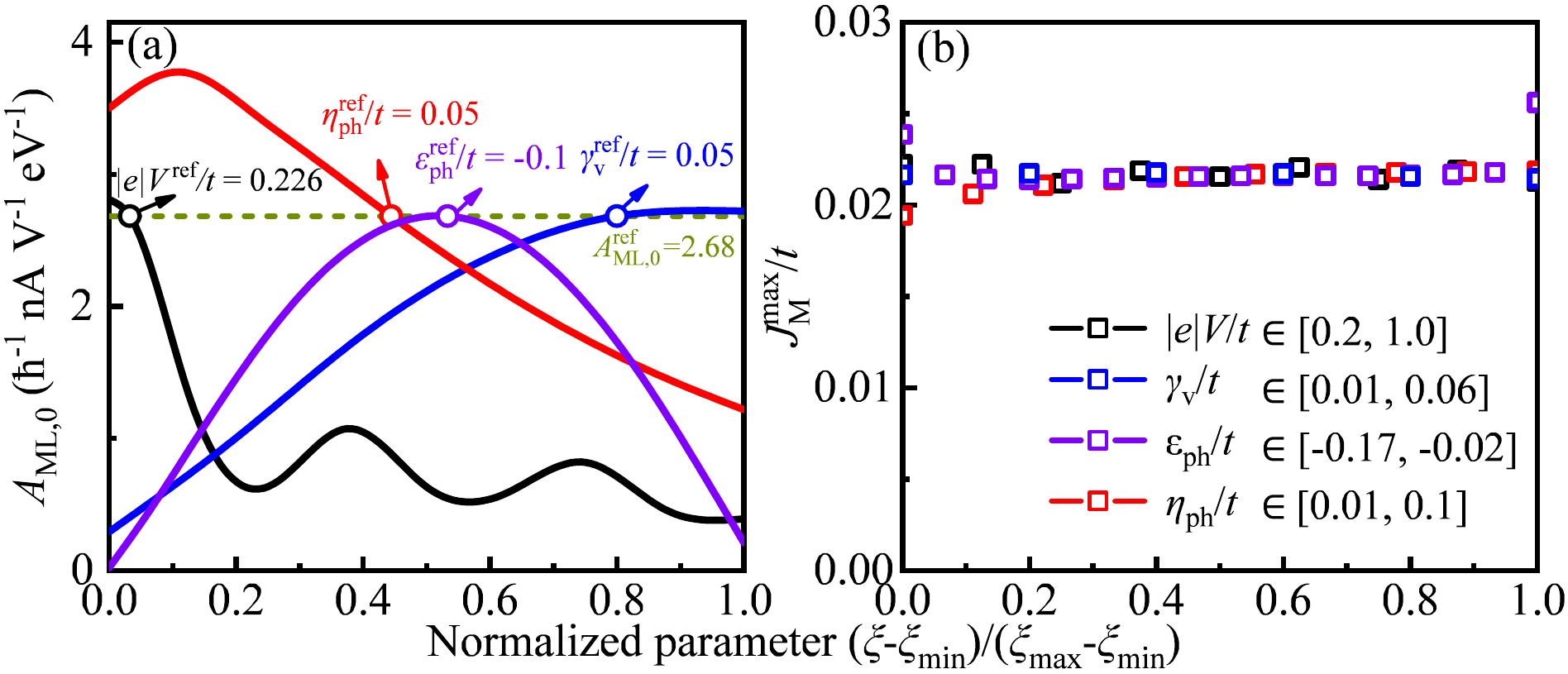}
\caption{
(a) Response coefficient $A_{\mathrm{ML},0}$
and (b) upper limit $J_\mathrm{M}^{\max}/t$ of the
bilinear regime versus bias voltage $V$,
interfacial coupling $\gamma_\mathrm{v}$,
phonon-induced energy shift $\varepsilon_\mathrm{ph}$,
and broadening $\eta_\mathrm{ph}$.
Each parameter $\xi$ is varied with the others fixed
at reference values.
Open circles and the dashed line in (a) separately mark
$\xi=\xi^\mathrm{ref}$ and
$A_{\mathrm{ML},0}^\mathrm{ref}$.
}
\label{fig4}
\end{figure}

Here we establish a \emph{parity-resolved} magnetoconductive readout of PAM in a chiral/magnetic current-in-plane device [Fig.~\ref{fig1}].
Incorporating s–ph coupling into a chiral virtual lead (CVL) framework, we reveal how PAM modulates the spin and directional selectivity of interfacial charge exchange and thereby electronic transport [Fig.~\ref{fig2}].
Parity resolution under independent reversals of magnetization and PAM isolates a \emph{doubly odd} conductance component that exhibits a \emph{bilinear} dependence on PAM and magnetic exchange splitting within a finite operating range [Figs.~\ref{fig3}(a)--(c)].
This bilinear relationship enables quantitative determination of PAM through calibration against a reference phonon state, without requiring prior knowledge of the response coefficient [Fig.~\ref{fig3}(d)].
The readout sensitivity is electrically tunable, while the bilinear regime remains robust against variations in typical transport parameters [Fig.~\ref{fig4}].
Our findings provide a physical principle for encoding PAM  in electronic transport and establish a theoretical foundation for its quantitative electrical readout.

\textit{System and model}---Figure~\ref{fig1}(a) shows
the chiral/ferromagnetic (FM) current-in-plane device,
with charge current along $y$ and magnetization along $z$.
The FM layer is modeled as a 1D chain connected to two
nonmagnetic real leads, and the chiral molecules hosting
chiral phonons as CVLs~\cite{PhysRevB.110.205422,PhysRevB.41.7411,PhysRevB.32.1846,8vs2-jvc4}.
Each FM site is coupled to a CVL, allowing interfacial
charge exchange with zero net current in each CVL.
The total Hamiltonian reads
$H=H_{\mathrm{L/R}}+H_{\mathrm S}
+{\textstyle\sum_i}H_{\mathrm v,i}
+H_{\mathrm{S-v}}+H_{\mathrm{S-L/R}}$,
where $H_{\mathrm{L/R}}$, $H_{\mathrm S}$, and
$H_{\mathrm v,i}$ describe the real leads, FM layer,
and $i$th CVL, respectively, and
$H_{\mathrm{S-v}}$ ($H_{\mathrm{S-L/R}}$) couples
the FM layer to the CVLs (real leads).
For the real leads,
$H_{\mathrm{L/R}}={\textstyle\sum_{p,\beta}}
\epsilon_{p,\beta}a_{p,\beta}^{\dagger}a_{p,\beta}$,
where $\epsilon_{p,\beta}$ is the electron energy
at momentum $p$ in lead $\beta=\mathrm{L,R}$.
The chemical potentials are
$\mu_{\mathrm{L/R}}=\varepsilon_{\mathrm{F,L/R}}\pm |e|V/2$,
with $\varepsilon_{\mathrm{F,L/R}}$ the equilibrium Fermi energies.
For the FM layer,
{\begin{equation}
\begin{aligned}
&H_{\mathrm{S}}
=-{\textstyle\sum_i}(\tau b_i^\dagger b_{i+1}+\mathrm{H.c.})
+{\textstyle\sum_i}J_\mathrm{M}b_i^\dagger\sigma_z b_i\\
&\phantom{H_{\mathrm{S}}={}}{}+
{\textstyle\sum_i}
\left[0.5-({i-1})/({N_{\mathrm{S}}-1})\right]
|e|V b_i^\dagger b_i,
\end{aligned}
\label{eq:HS}
\end{equation}}
while for equivalent CVLs (suppressing the index $i$),
$H_{\mathrm v}=H_{\mathrm v}^{0}+H_{\mathrm{ph}}
+H_{\mathrm{e-ph}}+H_{\mathrm{s-ph}}$, with
\begin{equation}
\begin{aligned}
&H^{0}_{\mathrm{v}}=-t{\textstyle\sum_k}a_k^{\dagger}
\left[e^{-\mathrm{i}kc}e^{\mathrm{i}\lambda\sigma_\mathrm{h}}
+e^{\mathrm{i}kc}e^{-\mathrm{i}\lambda\sigma_\mathrm{h}}\right]a_k,\\
&H_{\mathrm{ph}}=\hbar\omega_0
\left(b_{+,q_0}^{\dagger}b_{+,q_0}
+b_{-,-q_0}^{\dagger}b_{-,-q_0}+1\right),\\
&H_{\mathrm{e-ph}}=
\left({\alpha}/{\sqrt{N}}\right)\biggl[
{\textstyle\sum_k}a_k^{\dagger}a_{k-q_0}
\left(b_{+,q_0}+b_{-,-q_0}^{\dagger}\right)\\
&\phantom{H_{\mathrm{e-ph}}={}}+
{\textstyle\sum_k}a_k^{\dagger}a_{k+q_0}
\left(b_{+,q_0}^{\dagger}+b_{-,-q_0}\right)\biggr],\\
&H_{\mathrm{s-ph}}=\left({1}/{N}\right)g_{\mathrm{ph}}\hbar
{\textstyle\sum_k}a_k^{\dagger}\sigma_z a_k
\left(b_{+,q_0}^{\dagger}b_{+,q_0}
-b_{-,-q_0}^{\dagger}b_{-,-q_0}\right).
\end{aligned}
\label{eq:CVL}
\end{equation}
Here, $a_{p,\beta}^{\dagger}=
(a_{p,\beta,\uparrow}^{\dagger},a_{p,\beta,\downarrow}^{\dagger})$,
$b_i^{\dagger}=(b_{i\uparrow}^{\dagger},b_{i\downarrow}^{\dagger})$,
and $a_k^{\dagger}=(a_{k\uparrow}^{\dagger},a_{k\downarrow}^{\dagger})$
are electron creation spinors in the real leads, FM layer,
and CVLs, respectively, with $k$ the electron momentum.
The hopping amplitude is $\tau$ ($t$)
in the FM layer (CVLs).
In Eq.~(\ref{eq:HS}), the magnitude and sign of
$J_\mathrm{M}$ determine the spin splitting and
magnetization direction, respectively.
The last term describes the potential drop across
$N_\mathrm{S}$ sites under bias $V$, with $|e|$
the elementary charge.
In Eq.~(\ref{eq:CVL}), $c$ is the axial spacing between
neighboring molecular sites, $\lambda$ the chirality-induced
SOC strength, and $\sigma_\mathrm{h}$ the spin matrix
determined by the helical structure.
The operators $b_{\pm,\pm q_0}^{\dagger}$
($b_{\pm,\pm q_0}$) create (annihilate) two
time-reversal-related chiral phonon modes of frequency
$\omega_0$~\cite{PhysRevB.92.024421}.
The electron--phonon and s--ph coupling strengths
are $\alpha$ and $g_\mathrm{ph}$, respectively~\cite{Chen2026OAM}.
For stationary phonon occupations $N_\pm$, the net PAM
per molecular site is $L_\mathrm{ph}=\hbar(N_+-N_-)/N$,
with $N$ the number of sites per CVL.

Treating $H_{\mathrm{e-ph}}$ via the self-energy and
averaging $H_{\mathrm{s-ph}}$ over the phonon state,
we obtain
\begin{equation}
H^\mathrm{CVL}_\mathrm{eff}=H_{\mathrm{v}}^{0}
+\varepsilon_{\mathrm{ph}}{\textstyle\sum_k}a_k^{\dagger}a_k
+g_{\mathrm{ph}}L_\mathrm{ph}{\textstyle\sum_k}
a_k^{\dagger}\sigma_z a_k,
\label{eq:Heff}
\end{equation}
and the retarded Green's function of an isolated CVL,
$g^r=(\varepsilon-H^\mathrm{CVL}_\mathrm{eff}+\mathrm{i}\eta_{\mathrm{ph}})^{-1}$ {[Supplemental Material (SM), Sec.~I]~\cite{SM}}.
Within our self-energy approximation, the phonon-induced
energy shift $\varepsilon_\mathrm{ph}$ and broadening
$\eta_\mathrm{ph}$ depend only on $N_++N_-$ and are thus
invariant under PAM reversal.
In contrast, the s--ph term acts as an effective magnetic
field proportional to $N_+-N_-$, breaking time-reversal (TR)
symmetry [Fig.~\ref{fig1}(b)].

The coupling Hamiltonians are
$H_{\mathrm{S-v}}={\textstyle\sum_{i,k}}(\gamma_{\mathrm v}a_{k,i}^{\dagger}b_i+\mathrm{H.c.})$ and
$H_{\mathrm{S-L/R}}={\textstyle\sum_{p,\beta}}(\gamma_\beta a_{p,\beta}^{\dagger}b_{i_\beta}+\mathrm{H.c.})$,
where $\gamma_{\mathrm v}$ ($\gamma_\beta$) is the coupling
strength to the CVLs (real leads), with
$i_{\mathrm L}=1$ and $i_{\mathrm R}=N_{\mathrm S}$.
Within the wide-band approximation, the real-lead
self-energies $\Sigma_{\mathrm{L/R}}^{r/a}$ are energy and spin independent~\cite{metal-linewidth}, with linewidth matrices
$\Gamma_{\mathrm{L/R}}=\mathrm{i}(\Sigma_{\mathrm{L/R}}^r-\Sigma_{\mathrm{L/R}}^a)$.
The PAM-dependent CVL self-energy matrix $\Sigma_{i,k}^r$
has elements
$\Sigma_{i,k,ss^{\prime}}^r=\gamma_{\mathrm v}^2g^r(ks,ks^{\prime})$,
where $s$ and $s^{\prime}$ are spin indices.
The self-energies for electrons entering (leaving)
the $i$th CVL are
$\Sigma_i^{r\mathrm{\ in/out}}
={\textstyle\sum_{k\in\pm\frac{1}{2}\mathrm{BZ}}}
\Sigma_{i,k}^r$, where BZ denotes the first
Brillouin zone~\cite{PhysRevB.110.205422}.
The corresponding linewidth matrices
$\Gamma_i^{\mathrm{in/out}}=\mathrm{i}
(\Sigma_i^{r\mathrm{\ in/out}}-\Sigma_i^{a\mathrm{\ in/out}})$
encode the PAM-dependent spin and directional selectivity
of interfacial charge exchange [Fig.~\ref{fig1}(c), left].
The Green's function of the scattering region is
$G^r=(G^a)^\dagger=
(\varepsilon-H_{\mathrm S}-\Sigma_{\mathrm L}^r-\Sigma_{\mathrm R}^r
-{\textstyle\sum_i}\Sigma_i^r)^{-1}$,
with $\Sigma_i^r=\Sigma_i^{r\mathrm{\ in}}+\Sigma_i^{r\mathrm{\ out}}$.
The transmission from CVL $i$ to CVL $j$ is
$T_{j,i}=\operatorname{tr}
[\Gamma_j^{\mathrm{in}}G^r\Gamma_i^{\mathrm{out}}G^a]$,
and that from the left to the right lead is
$T_{\mathrm{R,L}}=\operatorname{tr}[\Gamma_{\mathrm R}G^r\Gamma_{\mathrm L}G^a]$.
The real-lead distribution functions are
$f_{\mathrm{L/R}}=f(\varepsilon-\mu_{\mathrm{L/R}})$,
while $f_i$ is determined by imposing zero net current
in CVL $i$ at each energy~\cite{PhysRevB.110.205422}.
Eliminating $f_i$ with $f_{\mathrm L}=1$ and
$f_{\mathrm R}=0$ yields the spin-resolved effective
transmission at the right lead {(SM, Sec.~II)~\cite{SM}},
\begin{equation}
T_{\mathrm{eff},s}(\varepsilon)
=T_{\mathrm{R},s,\mathrm{L}}
+{\textstyle\sum_{ij}}
T_{\mathrm{R},s,i}(W^{-1})_{ij}T_{j,\mathrm{L}}
=T_{\mathrm{coh},s}+T_{\mathrm{incoh},s},
\label{eq:Teff}
\end{equation}
where $W_{ij}={\textstyle\sum_{\nu\neq i}}T_{\nu,i}\delta_{ij}
-T_{i,j}(1-\delta_{ij})$,
with $\nu$ running over all real and virtual leads.
The two terms describe coherent transport through the FM
layer and CVL-mediated incoherent transport,
respectively~\cite{PASTAWSKI2002257,PhysRevB.85.155327}.
The conductance is given by
$G=(e/hV)\int[T_{\mathrm{R,L}}f_{\mathrm L}+{\textstyle\sum_i}T_{\mathrm R,i}f_i-(T_{\mathrm{L,R}}+{\textstyle\sum_i}T_{i,\mathrm R})f_{\mathrm R}]\mathrm d\varepsilon$.

\textit{Parity-resolved readout principle}---Through s--ph
coupling, PAM modifies interfacial charge exchange, making
the conductance $G(J_\mathrm{M},L_\mathrm{ph})$ dependent on
both magnetization and PAM.
To isolate their coupled transport response, we resolve
the conductance by parity under independent reversals
$\mathcal{R}_\mathrm{M}: J_\mathrm{M}\rightarrow-J_\mathrm{M}$
and
$\mathcal{R}_\mathrm{L}: L_\mathrm{ph}\rightarrow-L_\mathrm{ph}$.
Since $\mathcal{R}_\mathrm{M}^2=\mathcal{R}_\mathrm{L}^2=1$
and $[\mathcal{R}_\mathrm{M},\mathcal{R}_\mathrm{L}]=0$,
they generate a $\mathbb{Z}_2\times\mathbb{Z}_2$ group
in parameter space.
For fixed magnitudes $|J_\mathrm{M}|$ and $|L_\mathrm{ph}|$,
the four conductance configurations
$G_{s_\mathrm{M},s_\mathrm{L}}
=G(s_\mathrm{M}|J_\mathrm{M}|,s_\mathrm{L}|L_\mathrm{ph}|)$,
with $s_\mathrm{M},s_\mathrm{L}=\pm1$, admit the exact
decomposition
$G_{s_\mathrm{M},s_\mathrm{L}}=G^\mathrm{ee}+s_\mathrm{L}G^\mathrm{eo}+s_\mathrm{M}G^\mathrm{oe}+s_\mathrm{M}s_\mathrm{L}G^\mathrm{oo}$.
The character table of $\mathbb{Z}_2\times\mathbb{Z}_2$,
a Hadamard matrix~\cite{Serre1977,Horadam2007},
gives the parity projection
\begin{equation}
\begin{pmatrix}
G^\mathrm{ee}\\
G^\mathrm{eo}\\
G^\mathrm{oe}\\
G^\mathrm{oo}
\end{pmatrix}
=\frac{1}{4}
\begin{pmatrix}
1&1&1&1\\
1&1&-1&-1\\
1&-1&1&-1\\
1&-1&-1&1
\end{pmatrix}
\begin{pmatrix}
G_{M+L+}\\
G_{M-L+}\\
G_{M+L-}\\
G_{M-L-}
\end{pmatrix},
\label{eq:Hadamard}
\end{equation}
where $M\pm$ and $L\pm$ label opposite magnetization
and PAM configurations, respectively [Fig.~\ref{fig1}(c), right].
The first (second) superscript denotes the parity under
magnetization (PAM) reversal. In particular, $G^\mathrm{oo}$ is odd under either
individual reversal but even under their simultaneous reversal.

The conventional magnetoconductance
$\Delta G_{L\pm}=G_{M+L\pm}-G_{M-L\pm}
=2(G^\mathrm{oe}\pm G^\mathrm{oo})$
mixes two magnetization-odd components.
Independent reversal of PAM isolates the doubly odd response,
$G^\mathrm{oo}=(\Delta G_{L+}-\Delta G_{L-})/4$.
To reveal its leading-order behavior, we expand
the conductance around $J_\mathrm{M}=L_\mathrm{ph}=0$,
$G(J_\mathrm{M},L_\mathrm{ph})={\textstyle\sum_{m,n\geq0}}
A_{mn}J_\mathrm{M}^{m}L_\mathrm{ph}^{n}$.
The odd-odd projection retains only terms with both $m$ and $n$ odd, yielding
$G^\mathrm{oo}=A_{11}|J_\mathrm{M}||L_\mathrm{ph}|
+A_{31}|J_\mathrm{M}|^3|L_\mathrm{ph}|
+A_{13}|J_\mathrm{M}||L_\mathrm{ph}|^3+\cdots$.
When the leading mixed response dominates,
$G^\mathrm{oo}\simeq A_\mathrm{ML}|J_\mathrm{M}||L_\mathrm{ph}|$,
where $A_\mathrm{ML}=A_{11}
=\left.\partial_{J_\mathrm{M}}\partial_{L_\mathrm{ph}}
G^\mathrm{oo}\right|_{J_\mathrm{M}=L_\mathrm{ph}=0}$
is the mixed-response coefficient.
While the parity projection is exact, the existence and
extent of the bilinear regime are governed by the
microscopic transport properties.
Within the bilinear regime, the slope
$\kappa=\partial G^\mathrm{oo}/\partial|J_\mathrm{M}|
\simeq A_\mathrm{ML}|L_\mathrm{ph}|$
encodes the PAM magnitude.
Calibration against a reference phonon state with known PAM
magnitude $L_0$ enables quantitative electrical readout of
the unknown PAM magnitude of a target phonon state via
$L_\mathrm{ph}^{\mathrm{el}}=L_0\kappa/\kappa_0$, with $\kappa_0$ ($\kappa$) the measured
slopes for the reference (target) state.
We note that this readout requires no prior knowledge of the response
coefficient $A_\mathrm{ML}$ [Fig.~\ref{fig1}(d)].
Unless otherwise specified, we set
$N_\mathrm{S}=50$, $\tau=2.1~\mathrm{eV}$ {(FM layer)~\cite{PhysRevB.73.094433}};
$N=8$, {$c=0.2~\mathrm{nm},$} $t=1.0~\mathrm{eV}$, {$\lambda=0.078$},
$\varepsilon_\mathrm{ph}=-0.1~\mathrm{eV}$,
$\eta_\mathrm{ph}=0.05~\mathrm{eV}$,
$g_\mathrm{ph}=0.02~\mathrm{ps}^{-1}$ {(CVLs)~\cite{Polymorphism, PhysRevB.93.075407, l56v-mspq, jindal2026dft, PhysRevB.101.165102, Chen2026OAM}};
and $\gamma_\mathrm{v}=0.05~\mathrm{eV}$,
$\varepsilon_\mathrm{F,L/R}\equiv \varepsilon_\mathrm{F}=-0.26~\mathrm{eV}$,
$V=0.226~\mathrm{V}$ {(transport)~\cite{Atomic-Scale, PhysRevB.89.155139, Recommended, PhysRevB.110.205422}}.

\textit{PAM-controlled spin and directional selectivity}---We find that PAM modulates both the spin and directional
selectivity of interfacial charge exchange through the
interplay of two effective spin fields in the CVLs:
the chirality-induced SOC field, odd in $k$, and the
s--ph field, odd in $L_\mathrm{ph}$.
As $L_\mathrm{ph}$ increases from zero, the eigenlevels with
positive (negative) $\langle S_z\rangle$ shift upward
(downward) [Fig.~\ref{fig2}(a)].
The two fields reinforce each other at $-k$ but compete
at $+k$ [Eq.~\eqref{eq:Heff}], causing the two levels at $-k$ to move apart
and those at $+k$ to approach each other.
Reversing PAM interchanges the roles of the two momenta.
Without SOC, states at $\pm k$ with the
same spin remain degenerate [solid lines in Fig.~\ref{fig2}(a)].
Owing to the weak transverse SOC field, appreciable
spin mixing occurs only near degeneracy of levels
with opposite spin polarizations.

Although nonzero PAM breaks TR symmetry,
the effective CVL Hamiltonian obeys
$\Theta H^\mathrm{CVL}_\mathrm{eff}(k,s,L_\mathrm{ph})\Theta^{-1}
=H^\mathrm{CVL}_\mathrm{eff}(-k,-s,-L_\mathrm{ph})$,
with $\Theta$ the TR operator.
This relation yields
$\rho_s(\varepsilon,L_\mathrm{ph})
=\rho_{\bar{s}}(\varepsilon,-L_\mathrm{ph})$,
where $\bar{s}=-s$ denotes the opposite spin.
PAM reversal thus interchanges the spin-resolved density
of states (DOS) [Fig.~\ref{fig2}(b)], whose peak positions and widths reflect the CVL eigenenergies
and phonon-induced broadening $\eta_\mathrm{ph}$, respectively.
Since the interfacial charge exchange rate scales as
$\Gamma/\hbar$, charge exchange is enhanced near these resonances.
We focus on the weak spin-mixing regime, i.e.,
$|\Gamma_{s\bar{s}}^\mathrm{in/out}|
\ll\Gamma_{ss}^\mathrm{in/out}$ {(SM, Sec.~III)~\cite{SM}},
and write $\Gamma_s^\mathrm{in/out}
\equiv\Gamma_{ss}^\mathrm{in/out}$ for brevity.
The inequalities
$\Gamma_\uparrow^\mathrm{in/out}
\neq\Gamma_\downarrow^\mathrm{in/out}$
and $\Gamma_s^\mathrm{in}\neq\Gamma_s^\mathrm{out}$
manifest the spin and directional selectivity, respectively, both tunable by PAM
[Fig.~\ref{fig2}(c)].
 Note that the TR relation further yields
$\Gamma_s^\mathrm{in}(\varepsilon,L_\mathrm{ph})=\Gamma_{\bar{s}}^\mathrm{out}(\varepsilon,-L_\mathrm{ph})$.

The PAM-induced shifts of spin-dependent resonances
lead to pronounced linewidth differences
$\delta\Gamma_s^\mathrm{in/out}
=\Gamma_s^\mathrm{in/out}(L_\mathrm{ph})
-\Gamma_s^\mathrm{in/out}(-L_\mathrm{ph})$
[Fig.~\ref{fig2}(d)], with
$\delta\Gamma_s^\mathrm{in}
=-\delta\Gamma_{\bar{s}}^\mathrm{out}$
dictated by the TR relation.
Without SOC, the PAM-dependent spin selectivity persists,
whereas directional selectivity vanishes {(SM, Sec.~IV)~\cite{SM}}.
Thus, s--ph coupling makes the interfacial spin selectivity
PAM dependent, while chirality-induced SOC renders
the PAM-dependent response direction selective.

\textit{Parity-resolved electronic transport}---The spin and directional selectivity of interfacial
charge exchange shapes transport through the FM layer.
The spin-summed effective transmission
$T_\mathrm{eff}={\textstyle\sum_s}T_{\mathrm{eff},s}$
exhibits distinct spectra for opposite PAM orientations
[Fig.~\ref{fig3}(a)].
While $T_{M+L\pm}$ and $T_{M-L\pm}$ nearly overlap,
the relative magnitudes of $T_{M\pm L+}$ and $T_{M\pm L-}$
alternate with energy.
PAM reversal thus enhances transmission in some energy
regions while suppressing it in others.
This energy-selective modulation originates from the
distinct roles of interfacial charge exchange in coherent
and incoherent transport.
While $\Gamma^\mathrm{in}$ and $\Gamma^\mathrm{out}$
affect coherent transmission through their sum in the
CVL self-energy, they enter incoherent transmission
separately [Eq.~\eqref{eq:Teff}], with the latter
being more sensitive to $\Gamma^\mathrm{in}$ {(SM, Sec.~IV)~\cite{SM}}.
The relation $\delta\Gamma_s^\mathrm{in}
=-\delta\Gamma_{\bar{s}}^\mathrm{out}$
[Fig.~\ref{fig2}(d)] dictates that
${\textstyle\sum_s}(\delta\Gamma_s^\mathrm{in}
+\delta\Gamma_s^\mathrm{out})=0$,
whereas ${\textstyle\sum_s}\delta\Gamma_s^\mathrm{in}$
can be nonzero and energy dependent.
This asymmetry helps explain the incoherent
contribution's dominance in transmission changes
upon PAM reversal {[SM, Figs.~S3(c) and S3(d)]~\cite{SM}}.
Without SOC, $\Gamma_s^\mathrm{in}=\Gamma_s^\mathrm{out}$
and hence $\delta\Gamma_s^\mathrm{in}
=-\delta\Gamma_{\bar{s}}^\mathrm{in}$,
favoring cancellation between spin channels and
substantially reducing the transmission changes
upon PAM reversal {(SM, Fig.~S4 and S5)~\cite{SM}}.

Unlike PAM reversal, magnetization reversal leaves
$\Gamma^\mathrm{in}$ and $\Gamma^\mathrm{out}$ unchanged,
with only minor changes in incoherent transmission.
The magnetization-induced transmission difference
$\Delta T_{L\pm}=T_{M+L\pm}-T_{M-L\pm}$
is thus dominated by the coherent contribution
{[SM, Figs.~S3(a) and S3(b)]~\cite{SM}}, whose variation is limited
by the small energy separation between spin-dependent
resonances.
Despite its small magnitude, $\Delta T_{L\pm}$ can change
sign with PAM reversal or energy variation
[inset of Fig.~\ref{fig3}(a)].
The parity projection
$T^\mathrm{oo}=(\Delta T_{L+}-\Delta T_{L-})/4$
isolates the transmission component odd under both
magnetization and PAM reversal.
Increasing $|L_\mathrm{ph}|$ strengthens the effective
s--ph field, enhancing the magnitude of $T^\mathrm{oo}$
[Fig.~\ref{fig3}(b)].
The alternating signs of $T^\mathrm{oo}$ with energy
allow bias voltage to tune the relative weights of
positive and negative spectral contributions to
$G^\mathrm{oo}$, controlling the PAM readout
sensitivity.

\textit{Bilinearity and quantitative PAM readout}---PAM readout relies on bilinearity over
a finite parameter range.
To establish this range, we examine the \emph{effective}
response coefficient
$A_\mathrm{ML}\longrightarrow G^\mathrm{oo}/(J_\mathrm{M}L_\mathrm{ph})$
(hereafter $J_\mathrm{M}$ and $L_\mathrm{ph}$ denote
their respective magnitudes for brevity).
Remarkably, $A_\mathrm{ML}$ remains nearly independent
of $L_\mathrm{ph}$ throughout the range considered,
while decreasing with increasing $J_\mathrm{M}$
[Fig.~\ref{fig3}(c)].
This indicates that deviations from bilinearity arise
predominantly from higher-order terms in $J_\mathrm{M}$,
while the weak s--ph coupling suppresses
higher-order contributions in $L_\mathrm{ph}$
\cite{ph-splitting}.
With $A_{\mathrm{ML},0}$ evaluated at
$J_\mathrm{M}/t=0.001$ and $L_\mathrm{ph}=\hbar$,
we define the bilinear regime by
$|A_\mathrm{ML}/A_{\mathrm{ML},0}-1|<5\%$.
Its upper limit, $J_\mathrm{M}^{\max}/t\simeq0.02$,
is nearly independent of $L_\mathrm{ph}$, enabling
PAM readout over a broad range of phonon angular momenta.

The bilinear relation enables quantitative PAM readout
via reference-state calibration.
We take a reference state with $L_0=\hbar$.
Within the bilinear regime, $G^\mathrm{oo}$ varies
linearly with $J_\mathrm{M}$, with a slope proportional
to $L_\mathrm{ph}$ [Fig.~\ref{fig3}(d)].
Following our parity-resolved readout principle established above, the electrically
read out PAM is $L_\mathrm{ph}^\mathrm{el}=L_0\kappa/\kappa_0$.
No prior knowledge of $A_{\mathrm{ML},0}$ is required.
The excellent agreement between $L_\mathrm{ph}^\mathrm{el}$
and the input PAM [inset of Fig.~\ref{fig3}(d)]
demonstrates the quantitative capability of our readout
scheme. Notably, the weak $L_\mathrm{ph}$ dependence of $A_\mathrm{ML}$ also enables PAM readout at a fixed  $J_\mathrm{M}$ via
$L_\mathrm{ph}^{\mathrm{el}}\simeq L_0G^\mathrm{oo}/G_0^\mathrm{oo}$,
with $G_0^\mathrm{oo}$ the doubly odd conductance
of the reference state measured under otherwise
identical conditions. This fixed-$J_\mathrm{M}$ readout
avoids scanning $J_\mathrm{M}$.

\textit{Sensitivity and robustness of PAM readout}---
Within the bilinear regime, the PAM readout sensitivity
$\chi_\mathrm{ph}=\partial G^\mathrm{oo}/\partial L_\mathrm{ph}\simeq A_{\mathrm{ML},0}J_\mathrm{M}$
can be enhanced by increasing either $J_\mathrm{M}$
or $A_{\mathrm{ML},0}$.
To examine the parameter dependence of
$A_{\mathrm{ML},0}$, we introduce
$\boldsymbol{\xi}=(V,\gamma_\mathrm{v},\varepsilon_\mathrm{ph},\eta_\mathrm{ph})$
and vary each parameter individually, keeping the others at their reference values.
The response coefficient for the reference parameter
set $\boldsymbol{\xi}^\mathrm{ref}$ is denoted by
$A_{\mathrm{ML},0}^\mathrm{ref}\equiv A_{\mathrm{ML},0}(\boldsymbol{\xi}^\mathrm{ref})$.
The pronounced energy dependence of $T^\mathrm{oo}$
[Fig.~\ref{fig3}(b)] enables sensitivity tuning via
the bias voltage.
Meanwhile, $\gamma_\mathrm{v}$ governs the strength
of interfacial charge exchange, while
$\varepsilon_\mathrm{ph}$ and $\eta_\mathrm{ph}$ modify
the positions and widths of the CVL resonances,
respectively, offering additional routes for
sensitivity optimization [Fig.~\ref{fig4}(a)].

Remarkably, despite substantial variations in
$A_{\mathrm{ML},0}(\boldsymbol{\xi})$, the upper limit
of the bilinear regime remains close to
$J_\mathrm{M}^{\max}/t\simeq0.02$ over most of the
parameter ranges considered
[Fig.~\ref{fig4}(b); {SM, Sec.~V~\cite{SM}}].
The maximum readout sensitivity
$\chi_\mathrm{ph}^{\max}\simeq
A_{\mathrm{ML},0}J_\mathrm{M}^{\max}$
can thus be enhanced while keeping the bilinear
regime essentially unchanged.
Moreover, owing to the weak dependence of
$A_\mathrm{ML}$ on $L_\mathrm{ph}$ [Fig.~\ref{fig3}(c)],
the reference and target slopes share essentially
the same response coefficient
$A_{\mathrm{ML},0}(\boldsymbol{\xi})$ within the
bilinear regime for a given $\boldsymbol{\xi}$,
yielding $\kappa(\boldsymbol{\xi})/\kappa_0(\boldsymbol{\xi})\simeq L_\mathrm{ph}/L_0$.
The pronounced parameter dependence of $A_{\mathrm{ML},0}$
thus offers considerable flexibility in optimizing
readout sensitivity without compromising quantitative
PAM determination.

\textit{Concluding remarks}---We have established a physical principle for the quantitative electrical readout of PAM based on parity-resolved magnetoconductance. Independent reversals of magnetization and PAM isolate a doubly odd response, which exhibits a bilinear dependence on PAM and magnetic exchange splitting within a finite operating range. This enables quantitative PAM determination through reference-state calibration without prior knowledge of the response coefficient. Moreover, the readout sensitivity can be enhanced while keeping the bilinear regime essentially unchanged. Importantly, PAM can also be determined at a fixed nonzero $J_\mathrm{M}$ without scanning the magnetic exchange splitting, facilitating experimental implementation.
PAM can be generated by selectively exciting chiral
phonon modes with circularly polarized light and
reversed by switching the light
helicity~\cite{minakova2026observation,wang2026chiralphononmagnetism}.
Recent advances in electrical control of phonon
chirality~\cite{han2026coupled,grimes2026electric,yao2026chirality}
offer additional routes toward PAM generation and reversal,
further supporting the experimental feasibility of
our parity-resolved readout scheme.
Our findings open new possibilities for harnessing
lattice angular momentum as an electrically accessible
information-bearing degree of freedom.

\textit{Acknowledgments.} This work was supported by the National Natural Science Foundation of China (Grants No.~12674075, No.~12274256, No.~12474211, No.~11974047, No.~12022413, No. 92265104, No.~11674331, and No.~12504215), the Major Basic Program of Natural Science Foundation of Shandong Province (Grant No.~ZR2021ZD01), Beijing National Science Foundation (BJNSF) (Grant No.~F261004), the National Key R\&D Program of China (Grants No. 2022YFA1403200), and the ``Strategic Priority Research Program (B)'' of the Chinese Academy of Sciences (Grant No.~XDB33030100).


\begin{thebibliography}{67}%
\makeatletter
\providecommand \@ifxundefined [1]{%
 \@ifx{#1\undefined}
}%
\providecommand \@ifnum [1]{%
 \ifnum #1\expandafter \@firstoftwo
 \else \expandafter \@secondoftwo
 \fi
}%
\providecommand \@ifx [1]{%
 \ifx #1\expandafter \@firstoftwo
 \else \expandafter \@secondoftwo
 \fi
}%
\providecommand \natexlab [1]{#1}%
\providecommand \enquote  [1]{``#1''}%
\providecommand \bibnamefont  [1]{#1}%
\providecommand \bibfnamefont [1]{#1}%
\providecommand \citenamefont [1]{#1}%
\providecommand \href@noop [0]{\@secondoftwo}%
\providecommand \href [0]{\begingroup \@sanitize@url \@href}%
\providecommand \@href[1]{\@@startlink{#1}\@@href}%
\providecommand \@@href[1]{\endgroup#1\@@endlink}%
\providecommand \@sanitize@url [0]{\catcode `\\12\catcode `\$12\catcode
  `\&12\catcode `\#12\catcode `\^12\catcode `\_12\catcode `\%12\relax}%
\providecommand \@@startlink[1]{}%
\providecommand \@@endlink[0]{}%
\providecommand \url  [0]{\begingroup\@sanitize@url \@url }%
\providecommand \@url [1]{\endgroup\@href {#1}{\urlprefix }}%
\providecommand \urlprefix  [0]{URL }%
\providecommand \Eprint [0]{\href }%
\providecommand \doibase [0]{https://doi.org/}%
\providecommand \selectlanguage [0]{\@gobble}%
\providecommand \bibinfo  [0]{\@secondoftwo}%
\providecommand \bibfield  [0]{\@secondoftwo}%
\providecommand \translation [1]{[#1]}%
\providecommand \BibitemOpen [0]{}%
\providecommand \bibitemStop [0]{}%
\providecommand \bibitemNoStop [0]{.\EOS\space}%
\providecommand \EOS [0]{\spacefactor3000\relax}%
\providecommand \BibitemShut  [1]{\csname bibitem#1\endcsname}%
\let\auto@bib@innerbib\@empty
\bibitem [{\citenamefont {Zhang}\ and\ \citenamefont
  {Niu}(2014)}]{PhysRevLett.112.085503}%
  \BibitemOpen
  \bibfield  {author} {\bibinfo {author} {\bibfnamefont {L.}~\bibnamefont
  {Zhang}}\ and\ \bibinfo {author} {\bibfnamefont {Q.}~\bibnamefont {Niu}},\
  }\bibfield  {title} {\bibinfo {title} {Angular momentum of phonons and the
  {Einstein--de Haas} effect},\ }\href
  {https://doi.org/10.1103/PhysRevLett.112.085503} {\bibfield  {journal}
  {\bibinfo  {journal} {Phys. Rev. Lett.}\ }\textbf {\bibinfo {volume} {112}},\
  \bibinfo {pages} {085503} (\bibinfo {year} {2014})}\BibitemShut {NoStop}%
\bibitem [{\citenamefont {Juraschek}\ \emph {et~al.}(2025)\citenamefont
  {Juraschek}, \citenamefont {Geilhufe}, \citenamefont {Zhu}, \citenamefont
  {Basini}, \citenamefont {Baum}, \citenamefont {Baydin}, \citenamefont
  {Chaudhary}, \citenamefont {Fechner}, \citenamefont {Flebus}, \citenamefont
  {Grissonnanche}, \citenamefont {Kirilyuk}, \citenamefont {Lemeshko},
  \citenamefont {Maehrlein}, \citenamefont {Mignolet}, \citenamefont
  {Murakami}, \citenamefont {Niu}, \citenamefont {Nowak}, \citenamefont
  {Romao}, \citenamefont {Rostami}, \citenamefont {Satoh}, \citenamefont
  {Spaldin}, \citenamefont {Ueda},\ and\ \citenamefont
  {Zhang}}]{juraschek2025chiral}%
  \BibitemOpen
  \bibfield  {author} {\bibinfo {author} {\bibfnamefont {D.~M.}\ \bibnamefont
  {Juraschek}}, \bibinfo {author} {\bibfnamefont {R.~M.}\ \bibnamefont
  {Geilhufe}}, \bibinfo {author} {\bibfnamefont {H.}~\bibnamefont {Zhu}},
  \bibinfo {author} {\bibfnamefont {M.}~\bibnamefont {Basini}}, \bibinfo
  {author} {\bibfnamefont {P.}~\bibnamefont {Baum}}, \bibinfo {author}
  {\bibfnamefont {A.}~\bibnamefont {Baydin}}, \bibinfo {author} {\bibfnamefont
  {S.}~\bibnamefont {Chaudhary}}, \bibinfo {author} {\bibfnamefont
  {M.}~\bibnamefont {Fechner}}, \bibinfo {author} {\bibfnamefont
  {B.}~\bibnamefont {Flebus}}, \bibinfo {author} {\bibfnamefont
  {G.}~\bibnamefont {Grissonnanche}}, \bibinfo {author} {\bibfnamefont {A.~I.}\
  \bibnamefont {Kirilyuk}}, \bibinfo {author} {\bibfnamefont {M.}~\bibnamefont
  {Lemeshko}}, \bibinfo {author} {\bibfnamefont {S.~F.}\ \bibnamefont
  {Maehrlein}}, \bibinfo {author} {\bibfnamefont {M.}~\bibnamefont {Mignolet}},
  \bibinfo {author} {\bibfnamefont {S.}~\bibnamefont {Murakami}}, \bibinfo
  {author} {\bibfnamefont {Q.}~\bibnamefont {Niu}}, \bibinfo {author}
  {\bibfnamefont {U.}~\bibnamefont {Nowak}}, \bibinfo {author} {\bibfnamefont
  {C.~P.}\ \bibnamefont {Romao}}, \bibinfo {author} {\bibfnamefont
  {H.}~\bibnamefont {Rostami}}, \bibinfo {author} {\bibfnamefont
  {T.}~\bibnamefont {Satoh}}, \bibinfo {author} {\bibfnamefont {N.~A.}\
  \bibnamefont {Spaldin}}, \bibinfo {author} {\bibfnamefont {H.}~\bibnamefont
  {Ueda}},\ and\ \bibinfo {author} {\bibfnamefont {L.}~\bibnamefont {Zhang}},\
  }\bibfield  {title} {\bibinfo {title} {Chiral phonons},\ }\href
  {https://doi.org/10.1038/s41567-025-03001-9} {\bibfield  {journal} {\bibinfo
  {journal} {Nat. Phys.}\ }\textbf {\bibinfo {volume} {21}},\ \bibinfo {pages}
  {1532} (\bibinfo {year} {2025})}\BibitemShut {NoStop}%
\bibitem [{\citenamefont {Chen}\ \emph {et~al.}(2026)\citenamefont {Chen},
  \citenamefont {Sun}, \citenamefont {Zhao}, \citenamefont {Yang},
  \citenamefont {Yao}, \citenamefont {Fu}, \citenamefont {Liu},\ and\
  \citenamefont {Zhou}}]{Chen2026OAM}%
  \BibitemOpen
  \bibfield  {author} {\bibinfo {author} {\bibfnamefont {J.}~\bibnamefont
  {Chen}}, \bibinfo {author} {\bibfnamefont {H.}~\bibnamefont {Sun}}, \bibinfo
  {author} {\bibfnamefont {N.}~\bibnamefont {Zhao}}, \bibinfo {author}
  {\bibfnamefont {C.}~\bibnamefont {Yang}}, \bibinfo {author} {\bibfnamefont
  {Y.}~\bibnamefont {Yao}}, \bibinfo {author} {\bibfnamefont {J.}~\bibnamefont
  {Fu}}, \bibinfo {author} {\bibfnamefont {J.}~\bibnamefont {Liu}},\ and\
  \bibinfo {author} {\bibfnamefont {J.}~\bibnamefont {Zhou}},\ }\bibfield
  {title} {\bibinfo {title} {Electronic orbital angular momentum dynamics
  mediated by electron-chiral phonon interactions in helical chains},\ }\href
  {https://doi.org/10.1103/c42k-r3mm} {\bibfield  {journal} {\bibinfo
  {journal} {Phys. Rev. B}\ }\textbf {\bibinfo {volume} {114}},\ \bibinfo
  {pages} {094413} (\bibinfo {year} {2026})}\BibitemShut {NoStop}%
\bibitem [{\citenamefont {Strohm}\ \emph {et~al.}(2005)\citenamefont {Strohm},
  \citenamefont {Rikken},\ and\ \citenamefont {Wyder}}]{PhysRevLett.95.155901}%
  \BibitemOpen
  \bibfield  {author} {\bibinfo {author} {\bibfnamefont {C.}~\bibnamefont
  {Strohm}}, \bibinfo {author} {\bibfnamefont {G.~L. J.~A.}\ \bibnamefont
  {Rikken}},\ and\ \bibinfo {author} {\bibfnamefont {P.}~\bibnamefont
  {Wyder}},\ }\bibfield  {title} {\bibinfo {title} {Phenomenological evidence
  for the phonon {Hall} effect},\ }\href
  {https://doi.org/10.1103/PhysRevLett.95.155901} {\bibfield  {journal}
  {\bibinfo  {journal} {Phys. Rev. Lett.}\ }\textbf {\bibinfo {volume} {95}},\
  \bibinfo {pages} {155901} (\bibinfo {year} {2005})}\BibitemShut {NoStop}%
\bibitem [{\citenamefont {Sheng}\ \emph {et~al.}(2006)\citenamefont {Sheng},
  \citenamefont {Sheng},\ and\ \citenamefont {Ting}}]{PhysRevLett.96.155901}%
  \BibitemOpen
  \bibfield  {author} {\bibinfo {author} {\bibfnamefont {L.}~\bibnamefont
  {Sheng}}, \bibinfo {author} {\bibfnamefont {D.~N.}\ \bibnamefont {Sheng}},\
  and\ \bibinfo {author} {\bibfnamefont {C.~S.}\ \bibnamefont {Ting}},\
  }\bibfield  {title} {\bibinfo {title} {Theory of the phonon {Hall} effect in
  paramagnetic dielectrics},\ }\href
  {https://doi.org/10.1103/PhysRevLett.96.155901} {\bibfield  {journal}
  {\bibinfo  {journal} {Phys. Rev. Lett.}\ }\textbf {\bibinfo {volume} {96}},\
  \bibinfo {pages} {155901} (\bibinfo {year} {2006})}\BibitemShut {NoStop}%
\bibitem [{\citenamefont {Ren}\ \emph {et~al.}(2024)\citenamefont {Ren},
  \citenamefont {Rudner},\ and\ \citenamefont {Xiao}}]{PhysRevLett.132.096702}%
  \BibitemOpen
  \bibfield  {author} {\bibinfo {author} {\bibfnamefont {Y.}~\bibnamefont
  {Ren}}, \bibinfo {author} {\bibfnamefont {M.}~\bibnamefont {Rudner}},\ and\
  \bibinfo {author} {\bibfnamefont {D.}~\bibnamefont {Xiao}},\ }\bibfield
  {title} {\bibinfo {title} {Light-driven spontaneous phonon chirality and
  magnetization in paramagnets},\ }\href
  {https://doi.org/10.1103/PhysRevLett.132.096702} {\bibfield  {journal}
  {\bibinfo  {journal} {Phys. Rev. Lett.}\ }\textbf {\bibinfo {volume} {132}},\
  \bibinfo {pages} {096702} (\bibinfo {year} {2024})}\BibitemShut {NoStop}%
\bibitem [{\citenamefont {Juraschek}\ \emph {et~al.}(2022)\citenamefont
  {Juraschek}, \citenamefont {Neuman},\ and\ \citenamefont
  {Narang}}]{PhysRevResearch.4.013129}%
  \BibitemOpen
  \bibfield  {author} {\bibinfo {author} {\bibfnamefont {D.~M.}\ \bibnamefont
  {Juraschek}}, \bibinfo {author} {\bibfnamefont {T.}~\bibnamefont {Neuman}},\
  and\ \bibinfo {author} {\bibfnamefont {P.}~\bibnamefont {Narang}},\
  }\bibfield  {title} {\bibinfo {title} {Giant effective magnetic fields from
  optically driven chiral phonons in $4f$ paramagnets},\ }\href
  {https://doi.org/10.1103/PhysRevResearch.4.013129} {\bibfield  {journal}
  {\bibinfo  {journal} {Phys. Rev. Res.}\ }\textbf {\bibinfo {volume} {4}},\
  \bibinfo {pages} {013129} (\bibinfo {year} {2022})}\BibitemShut {NoStop}%
\bibitem [{\citenamefont {Kishine}\ \emph {et~al.}(2026)\citenamefont
  {Kishine}, \citenamefont {Ovchinnikov}, \citenamefont {Sato}, \citenamefont
  {Makarov},\ and\ \citenamefont {Lyakhov}}]{kishine2026inverse}%
  \BibitemOpen
  \bibfield  {author} {\bibinfo {author} {\bibfnamefont {J.-i.}\ \bibnamefont
  {Kishine}}, \bibinfo {author} {\bibfnamefont {A.~S.}\ \bibnamefont
  {Ovchinnikov}}, \bibinfo {author} {\bibfnamefont {M.}~\bibnamefont {Sato}},
  \bibinfo {author} {\bibfnamefont {G.~N.}\ \bibnamefont {Makarov}},\ and\
  \bibinfo {author} {\bibfnamefont {A.~D.}\ \bibnamefont {Lyakhov}},\
  }\bibfield  {title} {\bibinfo {title} {Inverse chiral phonon {Zeeman} effect
  in noncentrosymmetric crystals},\ }\href {https://arxiv.org/abs/2601.12763}
  {\bibfield  {journal} {\bibinfo  {journal} {arXiv:2601.12763}\ } (\bibinfo
  {year} {2026})}\BibitemShut {NoStop}%
\bibitem [{\citenamefont {Kim}\ \emph {et~al.}(2023)\citenamefont {Kim},
  \citenamefont {Vetter}, \citenamefont {Yan}, \citenamefont {Yang},
  \citenamefont {Wang}, \citenamefont {Sun}, \citenamefont {Yang},
  \citenamefont {Comstock}, \citenamefont {Li}, \citenamefont {Zhou},
  \citenamefont {Zhang}, \citenamefont {You}, \citenamefont {Sun},\ and\
  \citenamefont {Liu}}]{kim2023chiral}%
  \BibitemOpen
  \bibfield  {author} {\bibinfo {author} {\bibfnamefont {K.}~\bibnamefont
  {Kim}}, \bibinfo {author} {\bibfnamefont {E.}~\bibnamefont {Vetter}},
  \bibinfo {author} {\bibfnamefont {L.}~\bibnamefont {Yan}}, \bibinfo {author}
  {\bibfnamefont {C.}~\bibnamefont {Yang}}, \bibinfo {author} {\bibfnamefont
  {Z.}~\bibnamefont {Wang}}, \bibinfo {author} {\bibfnamefont {R.}~\bibnamefont
  {Sun}}, \bibinfo {author} {\bibfnamefont {Y.}~\bibnamefont {Yang}}, \bibinfo
  {author} {\bibfnamefont {A.~H.}\ \bibnamefont {Comstock}}, \bibinfo {author}
  {\bibfnamefont {X.}~\bibnamefont {Li}}, \bibinfo {author} {\bibfnamefont
  {J.}~\bibnamefont {Zhou}}, \bibinfo {author} {\bibfnamefont {L.}~\bibnamefont
  {Zhang}}, \bibinfo {author} {\bibfnamefont {W.}~\bibnamefont {You}}, \bibinfo
  {author} {\bibfnamefont {D.}~\bibnamefont {Sun}},\ and\ \bibinfo {author}
  {\bibfnamefont {J.}~\bibnamefont {Liu}},\ }\bibfield  {title} {\bibinfo
  {title} {Chiral-phonon-activated spin {Seebeck} effect},\ }\href
  {https://doi.org/10.1038/s41563-023-01473-9} {\bibfield  {journal} {\bibinfo
  {journal} {Nat. Mater.}\ }\textbf {\bibinfo {volume} {22}},\ \bibinfo {pages}
  {322} (\bibinfo {year} {2023})}\BibitemShut {NoStop}%
\bibitem [{\citenamefont {Basini}\ \emph {et~al.}(2024)\citenamefont {Basini},
  \citenamefont {Pancaldi}, \citenamefont {Wehinger}, \citenamefont {Udina},
  \citenamefont {Unikandanunni}, \citenamefont {Tadano}, \citenamefont
  {Hoffmann}, \citenamefont {Balatsky},\ and\ \citenamefont
  {Bonetti}}]{basini2024terahertz}%
  \BibitemOpen
  \bibfield  {author} {\bibinfo {author} {\bibfnamefont {M.}~\bibnamefont
  {Basini}}, \bibinfo {author} {\bibfnamefont {M.}~\bibnamefont {Pancaldi}},
  \bibinfo {author} {\bibfnamefont {B.}~\bibnamefont {Wehinger}}, \bibinfo
  {author} {\bibfnamefont {M.}~\bibnamefont {Udina}}, \bibinfo {author}
  {\bibfnamefont {V.}~\bibnamefont {Unikandanunni}}, \bibinfo {author}
  {\bibfnamefont {T.}~\bibnamefont {Tadano}}, \bibinfo {author} {\bibfnamefont
  {M.~C.}\ \bibnamefont {Hoffmann}}, \bibinfo {author} {\bibfnamefont {A.~V.}\
  \bibnamefont {Balatsky}},\ and\ \bibinfo {author} {\bibfnamefont
  {S.}~\bibnamefont {Bonetti}},\ }\bibfield  {title} {\bibinfo {title}
  {Terahertz electric-field-driven dynamical multiferroicity in {SrTiO$_3$}},\
  }\href {https://doi.org/10.1038/s41586-024-07175-9} {\bibfield  {journal}
  {\bibinfo  {journal} {Nature}\ }\textbf {\bibinfo {volume} {628}},\ \bibinfo
  {pages} {534} (\bibinfo {year} {2024})}\BibitemShut {NoStop}%
\bibitem [{\citenamefont {Jeong}\ \emph {et~al.}(2022)\citenamefont {Jeong},
  \citenamefont {Kim}, \citenamefont {Seo}, \citenamefont {Park}, \citenamefont
  {Jeong}, \citenamefont {Kim}, \citenamefont {Lauter}, \citenamefont {Egami},
  \citenamefont {Han},\ and\ \citenamefont {Choi}}]{sciadv.abm4005}%
  \BibitemOpen
  \bibfield  {author} {\bibinfo {author} {\bibfnamefont {S.~G.}\ \bibnamefont
  {Jeong}}, \bibinfo {author} {\bibfnamefont {J.}~\bibnamefont {Kim}}, \bibinfo
  {author} {\bibfnamefont {A.}~\bibnamefont {Seo}}, \bibinfo {author}
  {\bibfnamefont {S.}~\bibnamefont {Park}}, \bibinfo {author} {\bibfnamefont
  {H.~Y.}\ \bibnamefont {Jeong}}, \bibinfo {author} {\bibfnamefont {Y.-M.}\
  \bibnamefont {Kim}}, \bibinfo {author} {\bibfnamefont {V.}~\bibnamefont
  {Lauter}}, \bibinfo {author} {\bibfnamefont {T.}~\bibnamefont {Egami}},
  \bibinfo {author} {\bibfnamefont {J.~H.}\ \bibnamefont {Han}},\ and\ \bibinfo
  {author} {\bibfnamefont {W.~S.}\ \bibnamefont {Choi}},\ }\bibfield  {title}
  {\bibinfo {title} {Unconventional interlayer exchange coupling via chiral
  phonons in synthetic magnetic oxide heterostructures},\ }\href
  {https://doi.org/10.1126/sciadv.abm4005} {\bibfield  {journal} {\bibinfo
  {journal} {Sci. Adv.}\ }\textbf {\bibinfo {volume} {8}},\ \bibinfo {pages}
  {eabm4005} (\bibinfo {year} {2022})}\BibitemShut {NoStop}%
\bibitem [{\citenamefont {Davies}\ \emph {et~al.}(2024)\citenamefont {Davies},
  \citenamefont {Fennema}, \citenamefont {Tsukamoto}, \citenamefont
  {Razdolski}, \citenamefont {Kimel},\ and\ \citenamefont
  {Kirilyuk}}]{davies2024phononic}%
  \BibitemOpen
  \bibfield  {author} {\bibinfo {author} {\bibfnamefont {C.~S.}\ \bibnamefont
  {Davies}}, \bibinfo {author} {\bibfnamefont {F.~G.~N.}\ \bibnamefont
  {Fennema}}, \bibinfo {author} {\bibfnamefont {A.}~\bibnamefont {Tsukamoto}},
  \bibinfo {author} {\bibfnamefont {I.}~\bibnamefont {Razdolski}}, \bibinfo
  {author} {\bibfnamefont {A.~V.}\ \bibnamefont {Kimel}},\ and\ \bibinfo
  {author} {\bibfnamefont {A.}~\bibnamefont {Kirilyuk}},\ }\bibfield  {title}
  {\bibinfo {title} {Phononic switching of magnetization by the ultrafast
  {Barnett} effect},\ }\href {https://doi.org/10.1038/s41586-024-07200-x}
  {\bibfield  {journal} {\bibinfo  {journal} {Nature}\ }\textbf {\bibinfo
  {volume} {628}},\ \bibinfo {pages} {540} (\bibinfo {year}
  {2024})}\BibitemShut {NoStop}%
\bibitem [{\citenamefont {Gill}\ \emph {et~al.}(2026)\citenamefont {Gill},
  \citenamefont {Yagmur}, \citenamefont {Rogers}, \citenamefont {Benson},
  \citenamefont {Fox}, \citenamefont {Muggleton}, \citenamefont {Aslam},
  \citenamefont {McCluskey}, \citenamefont {Robinson}, \citenamefont
  {Cespedes}, \citenamefont {Hickey}, \citenamefont {Moorsom}, \citenamefont
  {Gregg}, \citenamefont {Linfield}, \citenamefont {Dhillon}, \citenamefont
  {Sasaki},\ and\ \citenamefont {Freeman}}]{adma.75389}%
  \BibitemOpen
  \bibfield  {author} {\bibinfo {author} {\bibfnamefont {T.~B.}\ \bibnamefont
  {Gill}}, \bibinfo {author} {\bibfnamefont {A.}~\bibnamefont {Yagmur}},
  \bibinfo {author} {\bibfnamefont {M.}~\bibnamefont {Rogers}}, \bibinfo
  {author} {\bibfnamefont {L.}~\bibnamefont {Benson}}, \bibinfo {author}
  {\bibfnamefont {N.}~\bibnamefont {Fox}}, \bibinfo {author} {\bibfnamefont
  {B.}~\bibnamefont {Muggleton}}, \bibinfo {author} {\bibfnamefont
  {Z.}~\bibnamefont {Aslam}}, \bibinfo {author} {\bibfnamefont
  {C.}~\bibnamefont {McCluskey}}, \bibinfo {author} {\bibfnamefont
  {P.}~\bibnamefont {Robinson}}, \bibinfo {author} {\bibfnamefont
  {O.}~\bibnamefont {Cespedes}}, \bibinfo {author} {\bibfnamefont
  {B.}~\bibnamefont {Hickey}}, \bibinfo {author} {\bibfnamefont
  {T.}~\bibnamefont {Moorsom}}, \bibinfo {author} {\bibfnamefont
  {M.}~\bibnamefont {Gregg}}, \bibinfo {author} {\bibfnamefont {E.~H.}\
  \bibnamefont {Linfield}}, \bibinfo {author} {\bibfnamefont {S.}~\bibnamefont
  {Dhillon}}, \bibinfo {author} {\bibfnamefont {S.}~\bibnamefont {Sasaki}},\
  and\ \bibinfo {author} {\bibfnamefont {J.~R.}\ \bibnamefont {Freeman}},\
  }\bibfield  {title} {\bibinfo {title} {Chiral phonon--driven ultrafast spin
  currents in a non-magnetic ferroelectric},\ }\href
  {https://doi.org/10.1002/adma.75389} {\bibfield  {journal} {\bibinfo
  {journal} {Adv. Mater.}\ }\textbf {\bibinfo {volume} {38}},\ \bibinfo {pages}
  {e75389} (\bibinfo {year} {2026})}\BibitemShut {NoStop}%
\bibitem [{\citenamefont {Sasaki}\ \emph {et~al.}(2021)\citenamefont {Sasaki},
  \citenamefont {Nii},\ and\ \citenamefont {Onose}}]{sasaki2021magnetization}%
  \BibitemOpen
  \bibfield  {author} {\bibinfo {author} {\bibfnamefont {R.}~\bibnamefont
  {Sasaki}}, \bibinfo {author} {\bibfnamefont {Y.}~\bibnamefont {Nii}},\ and\
  \bibinfo {author} {\bibfnamefont {Y.}~\bibnamefont {Onose}},\ }\bibfield
  {title} {\bibinfo {title} {Magnetization control by angular momentum transfer
  from surface acoustic wave to ferromagnetic spin moments},\ }\href
  {https://doi.org/10.1038/s41467-021-22728-6} {\bibfield  {journal} {\bibinfo
  {journal} {Nat. Commun.}\ }\textbf {\bibinfo {volume} {12}},\ \bibinfo
  {pages} {2599} (\bibinfo {year} {2021})}\BibitemShut {NoStop}%
\bibitem [{\citenamefont {Ohe}\ \emph {et~al.}(2024)\citenamefont {Ohe},
  \citenamefont {Shishido}, \citenamefont {Kato}, \citenamefont {Utsumi},
  \citenamefont {Matsuura},\ and\ \citenamefont
  {Togawa}}]{PhysRevLett.132.056302}%
  \BibitemOpen
  \bibfield  {author} {\bibinfo {author} {\bibfnamefont {K.}~\bibnamefont
  {Ohe}}, \bibinfo {author} {\bibfnamefont {H.}~\bibnamefont {Shishido}},
  \bibinfo {author} {\bibfnamefont {M.}~\bibnamefont {Kato}}, \bibinfo {author}
  {\bibfnamefont {S.}~\bibnamefont {Utsumi}}, \bibinfo {author} {\bibfnamefont
  {H.}~\bibnamefont {Matsuura}},\ and\ \bibinfo {author} {\bibfnamefont
  {Y.}~\bibnamefont {Togawa}},\ }\bibfield  {title} {\bibinfo {title}
  {Chirality-induced selectivity of phonon angular momenta in chiral quartz
  crystals},\ }\href {https://doi.org/10.1103/PhysRevLett.132.056302}
  {\bibfield  {journal} {\bibinfo  {journal} {Phys. Rev. Lett.}\ }\textbf
  {\bibinfo {volume} {132}},\ \bibinfo {pages} {056302} (\bibinfo {year}
  {2024})}\BibitemShut {NoStop}%
\bibitem [{\citenamefont {Funato}\ \emph {et~al.}(2024)\citenamefont {Funato},
  \citenamefont {Matsuo},\ and\ \citenamefont {Kato}}]{PhysRevLett.132.236201}%
  \BibitemOpen
  \bibfield  {author} {\bibinfo {author} {\bibfnamefont {T.}~\bibnamefont
  {Funato}}, \bibinfo {author} {\bibfnamefont {M.}~\bibnamefont {Matsuo}},\
  and\ \bibinfo {author} {\bibfnamefont {T.}~\bibnamefont {Kato}},\ }\bibfield
  {title} {\bibinfo {title} {Chirality-induced phonon-spin conversion at an
  interface},\ }\href {https://doi.org/10.1103/PhysRevLett.132.236201}
  {\bibfield  {journal} {\bibinfo  {journal} {Phys. Rev. Lett.}\ }\textbf
  {\bibinfo {volume} {132}},\ \bibinfo {pages} {236201} (\bibinfo {year}
  {2024})}\BibitemShut {NoStop}%
\bibitem [{\citenamefont {Nabei}\ \emph {et~al.}(2026)\citenamefont {Nabei},
  \citenamefont {Yang}, \citenamefont {Sun}, \citenamefont {Jones},
  \citenamefont {Mai}, \citenamefont {Wang}, \citenamefont {Bodin},
  \citenamefont {Pandey}, \citenamefont {Wang}, \citenamefont {Xiong},
  \citenamefont {Comstock}, \citenamefont {Ewing}, \citenamefont {Bingen},
  \citenamefont {Sun}, \citenamefont {Smirnov}, \citenamefont {Zhang},
  \citenamefont {Hoffmann}, \citenamefont {Rao}, \citenamefont {Hu},
  \citenamefont {Vardeny}, \citenamefont {Yan}, \citenamefont {Li},
  \citenamefont {Zhou}, \citenamefont {Liu},\ and\ \citenamefont
  {Sun}}]{nabei2026orbital}%
  \BibitemOpen
  \bibfield  {author} {\bibinfo {author} {\bibfnamefont {Y.}~\bibnamefont
  {Nabei}}, \bibinfo {author} {\bibfnamefont {C.}~\bibnamefont {Yang}},
  \bibinfo {author} {\bibfnamefont {H.}~\bibnamefont {Sun}}, \bibinfo {author}
  {\bibfnamefont {H.}~\bibnamefont {Jones}}, \bibinfo {author} {\bibfnamefont
  {T.}~\bibnamefont {Mai}}, \bibinfo {author} {\bibfnamefont {T.}~\bibnamefont
  {Wang}}, \bibinfo {author} {\bibfnamefont {R.}~\bibnamefont {Bodin}},
  \bibinfo {author} {\bibfnamefont {B.}~\bibnamefont {Pandey}}, \bibinfo
  {author} {\bibfnamefont {Z.}~\bibnamefont {Wang}}, \bibinfo {author}
  {\bibfnamefont {Y.}~\bibnamefont {Xiong}}, \bibinfo {author} {\bibfnamefont
  {A.~H.}\ \bibnamefont {Comstock}}, \bibinfo {author} {\bibfnamefont
  {B.}~\bibnamefont {Ewing}}, \bibinfo {author} {\bibfnamefont
  {J.}~\bibnamefont {Bingen}}, \bibinfo {author} {\bibfnamefont
  {R.}~\bibnamefont {Sun}}, \bibinfo {author} {\bibfnamefont {D.}~\bibnamefont
  {Smirnov}}, \bibinfo {author} {\bibfnamefont {W.}~\bibnamefont {Zhang}},
  \bibinfo {author} {\bibfnamefont {A.}~\bibnamefont {Hoffmann}}, \bibinfo
  {author} {\bibfnamefont {R.}~\bibnamefont {Rao}}, \bibinfo {author}
  {\bibfnamefont {M.}~\bibnamefont {Hu}}, \bibinfo {author} {\bibfnamefont
  {Z.~V.}\ \bibnamefont {Vardeny}}, \bibinfo {author} {\bibfnamefont
  {B.}~\bibnamefont {Yan}}, \bibinfo {author} {\bibfnamefont {X.}~\bibnamefont
  {Li}}, \bibinfo {author} {\bibfnamefont {J.}~\bibnamefont {Zhou}}, \bibinfo
  {author} {\bibfnamefont {J.}~\bibnamefont {Liu}},\ and\ \bibinfo {author}
  {\bibfnamefont {D.}~\bibnamefont {Sun}},\ }\bibfield  {title} {\bibinfo
  {title} {Orbital {Seebeck} effect induced by chiral phonons},\ }\href
  {https://doi.org/10.1038/s41567-025-03134-x} {\bibfield  {journal} {\bibinfo
  {journal} {Nat. Phys.}\ }\textbf {\bibinfo {volume} {22}},\ \bibinfo {pages}
  {245} (\bibinfo {year} {2026})}\BibitemShut {NoStop}%
\bibitem [{\citenamefont {Kato}\ \emph {et~al.}(2026)\citenamefont {Kato},
  \citenamefont {Yokoshi},\ and\ \citenamefont {Kishine}}]{kr19-7s6q}%
  \BibitemOpen
  \bibfield  {author} {\bibinfo {author} {\bibfnamefont {A.}~\bibnamefont
  {Kato}}, \bibinfo {author} {\bibfnamefont {N.}~\bibnamefont {Yokoshi}},\ and\
  \bibinfo {author} {\bibfnamefont {J.-i.}\ \bibnamefont {Kishine}},\
  }\bibfield  {title} {\bibinfo {title} {Effective electron coupling to phonon
  mechanical angular momentum in helical systems},\ }\href
  {https://doi.org/10.1103/kr19-7s6q} {\bibfield  {journal} {\bibinfo
  {journal} {Phys. Rev. B}\ }\textbf {\bibinfo {volume} {114}},\ \bibinfo
  {pages} {165118} (\bibinfo {year} {2026})}\BibitemShut {NoStop}%
\bibitem [{\citenamefont {Qin}\ \emph {et~al.}(2025)\citenamefont {Qin},
  \citenamefont {Yang}, \citenamefont {Sun}, \citenamefont {Liu},\ and\
  \citenamefont {Blum}}]{Qin2025Barnett}%
  \BibitemOpen
  \bibfield  {author} {\bibinfo {author} {\bibfnamefont {X.}~\bibnamefont
  {Qin}}, \bibinfo {author} {\bibfnamefont {C.}~\bibnamefont {Yang}}, \bibinfo
  {author} {\bibfnamefont {D.}~\bibnamefont {Sun}}, \bibinfo {author}
  {\bibfnamefont {J.}~\bibnamefont {Liu}},\ and\ \bibinfo {author}
  {\bibfnamefont {V.}~\bibnamefont {Blum}},\ }\bibfield  {title} {\bibinfo
  {title} {Chiral phonon-induced spin transport via microscopic {Barnett}
  effect},\ }\href {https://doi.org/10.1103/kp6b-2kxz} {\bibfield  {journal}
  {\bibinfo  {journal} {Phys. Rev. Lett.}\ }\textbf {\bibinfo {volume} {135}},\
  \bibinfo {pages} {076703} (\bibinfo {year} {2025})}\BibitemShut {NoStop}%
\bibitem [{\citenamefont {Sun}\ \emph {et~al.}(2026{\natexlab{a}})\citenamefont
  {Sun}, \citenamefont {Wang}, \citenamefont {Chen}, \citenamefont {Wang},
  \citenamefont {Li}, \citenamefont {Chen},\ and\ \citenamefont
  {Zhang}}]{SUN20261}%
  \BibitemOpen
  \bibfield  {author} {\bibinfo {author} {\bibfnamefont {H.}~\bibnamefont
  {Sun}}, \bibinfo {author} {\bibfnamefont {T.}~\bibnamefont {Wang}}, \bibinfo
  {author} {\bibfnamefont {Z.}~\bibnamefont {Chen}}, \bibinfo {author}
  {\bibfnamefont {Y.}~\bibnamefont {Wang}}, \bibinfo {author} {\bibfnamefont
  {X.}~\bibnamefont {Li}}, \bibinfo {author} {\bibfnamefont {H.}~\bibnamefont
  {Chen}},\ and\ \bibinfo {author} {\bibfnamefont {L.}~\bibnamefont {Zhang}},\
  }\bibfield  {title} {\bibinfo {title} {The rise of chiral phononics: From
  fundamental concepts to emergent quasiparticle interactions},\ }\href
  {https://doi.org/10.1016/j.physrep.2026.07.002} {\bibfield  {journal}
  {\bibinfo  {journal} {Phys. Rep.}\ }\textbf {\bibinfo {volume} {1195}},\
  \bibinfo {pages} {1} (\bibinfo {year} {2026}{\natexlab{a}})}\BibitemShut
  {NoStop}%
\bibitem [{\citenamefont {Che}\ \emph {et~al.}(2025)\citenamefont {Che},
  \citenamefont {Liang}, \citenamefont {Cui}, \citenamefont {Li}, \citenamefont
  {Lu}, \citenamefont {Sang}, \citenamefont {Li}, \citenamefont {Dong},
  \citenamefont {Zhao}, \citenamefont {Zhang}, \citenamefont {Sun},
  \citenamefont {Jiang}, \citenamefont {Liu}, \citenamefont {Jin},
  \citenamefont {Zhang},\ and\ \citenamefont {Yang}}]{PhysRevLett.134.196906}%
  \BibitemOpen
  \bibfield  {author} {\bibinfo {author} {\bibfnamefont {M.}~\bibnamefont
  {Che}}, \bibinfo {author} {\bibfnamefont {J.}~\bibnamefont {Liang}}, \bibinfo
  {author} {\bibfnamefont {Y.}~\bibnamefont {Cui}}, \bibinfo {author}
  {\bibfnamefont {H.}~\bibnamefont {Li}}, \bibinfo {author} {\bibfnamefont
  {B.}~\bibnamefont {Lu}}, \bibinfo {author} {\bibfnamefont {W.}~\bibnamefont
  {Sang}}, \bibinfo {author} {\bibfnamefont {X.}~\bibnamefont {Li}}, \bibinfo
  {author} {\bibfnamefont {X.}~\bibnamefont {Dong}}, \bibinfo {author}
  {\bibfnamefont {L.}~\bibnamefont {Zhao}}, \bibinfo {author} {\bibfnamefont
  {S.}~\bibnamefont {Zhang}}, \bibinfo {author} {\bibfnamefont
  {T.}~\bibnamefont {Sun}}, \bibinfo {author} {\bibfnamefont {W.}~\bibnamefont
  {Jiang}}, \bibinfo {author} {\bibfnamefont {E.}~\bibnamefont {Liu}}, \bibinfo
  {author} {\bibfnamefont {F.}~\bibnamefont {Jin}}, \bibinfo {author}
  {\bibfnamefont {T.}~\bibnamefont {Zhang}},\ and\ \bibinfo {author}
  {\bibfnamefont {L.}~\bibnamefont {Yang}},\ }\bibfield  {title} {\bibinfo
  {title} {Magnetic order induced chiral phonons in a ferromagnetic {Weyl}
  semimetal},\ }\href {https://doi.org/10.1103/PhysRevLett.134.196906}
  {\bibfield  {journal} {\bibinfo  {journal} {Phys. Rev. Lett.}\ }\textbf
  {\bibinfo {volume} {134}},\ \bibinfo {pages} {196906} (\bibinfo {year}
  {2025})}\BibitemShut {NoStop}%
\bibitem [{\citenamefont {Ishito}\ \emph {et~al.}(2023)\citenamefont {Ishito},
  \citenamefont {Mao}, \citenamefont {Kousaka}, \citenamefont {Togawa},
  \citenamefont {Iwasaki}, \citenamefont {Zhang}, \citenamefont {Murakami},
  \citenamefont {Kishine},\ and\ \citenamefont {Satoh}}]{ishito2023truly}%
  \BibitemOpen
  \bibfield  {author} {\bibinfo {author} {\bibfnamefont {K.}~\bibnamefont
  {Ishito}}, \bibinfo {author} {\bibfnamefont {H.}~\bibnamefont {Mao}},
  \bibinfo {author} {\bibfnamefont {Y.}~\bibnamefont {Kousaka}}, \bibinfo
  {author} {\bibfnamefont {Y.}~\bibnamefont {Togawa}}, \bibinfo {author}
  {\bibfnamefont {S.}~\bibnamefont {Iwasaki}}, \bibinfo {author} {\bibfnamefont
  {T.}~\bibnamefont {Zhang}}, \bibinfo {author} {\bibfnamefont
  {S.}~\bibnamefont {Murakami}}, \bibinfo {author} {\bibfnamefont {J.-i.}\
  \bibnamefont {Kishine}},\ and\ \bibinfo {author} {\bibfnamefont
  {T.}~\bibnamefont {Satoh}},\ }\bibfield  {title} {\bibinfo {title} {Truly
  chiral phonons in $\alpha$-{HgS}},\ }\href
  {https://doi.org/10.1038/s41567-022-01790-x} {\bibfield  {journal} {\bibinfo
  {journal} {Nat. Phys.}\ }\textbf {\bibinfo {volume} {19}},\ \bibinfo {pages}
  {35} (\bibinfo {year} {2023})}\BibitemShut {NoStop}%
\bibitem [{\citenamefont {Ueda}\ \emph {et~al.}(2023)\citenamefont {Ueda},
  \citenamefont {Garc{\'i}a-Fern{\'a}ndez}, \citenamefont {Agrestini},
  \citenamefont {Romao}, \citenamefont {van~den Brink}, \citenamefont
  {Spaldin}, \citenamefont {Zhou},\ and\ \citenamefont
  {Staub}}]{ueda2023chiral}%
  \BibitemOpen
  \bibfield  {author} {\bibinfo {author} {\bibfnamefont {H.}~\bibnamefont
  {Ueda}}, \bibinfo {author} {\bibfnamefont {M.}~\bibnamefont
  {Garc{\'i}a-Fern{\'a}ndez}}, \bibinfo {author} {\bibfnamefont
  {S.}~\bibnamefont {Agrestini}}, \bibinfo {author} {\bibfnamefont {C.~P.}\
  \bibnamefont {Romao}}, \bibinfo {author} {\bibfnamefont {J.}~\bibnamefont
  {van~den Brink}}, \bibinfo {author} {\bibfnamefont {N.~A.}\ \bibnamefont
  {Spaldin}}, \bibinfo {author} {\bibfnamefont {K.-J.}\ \bibnamefont {Zhou}},\
  and\ \bibinfo {author} {\bibfnamefont {U.}~\bibnamefont {Staub}},\ }\bibfield
   {title} {\bibinfo {title} {Chiral phonons in quartz probed by {X}-rays},\
  }\href {https://doi.org/10.1038/s41586-023-06016-5} {\bibfield  {journal}
  {\bibinfo  {journal} {Nature}\ }\textbf {\bibinfo {volume} {618}},\ \bibinfo
  {pages} {946} (\bibinfo {year} {2023})}\BibitemShut {NoStop}%
\bibitem [{\citenamefont {Sun}\ \emph {et~al.}(2026{\natexlab{b}})\citenamefont
  {Sun}, \citenamefont {Hou}, \citenamefont {Said}, \citenamefont {Pei},
  \citenamefont {Ma}, \citenamefont {Tian},\ and\ \citenamefont
  {Li}}]{5cks-j4ht}%
  \BibitemOpen
  \bibfield  {author} {\bibinfo {author} {\bibfnamefont {Q.}~\bibnamefont
  {Sun}}, \bibinfo {author} {\bibfnamefont {S.}~\bibnamefont {Hou}}, \bibinfo
  {author} {\bibfnamefont {A.~H.}\ \bibnamefont {Said}}, \bibinfo {author}
  {\bibfnamefont {Y.}~\bibnamefont {Pei}}, \bibinfo {author} {\bibfnamefont
  {J.}~\bibnamefont {Ma}}, \bibinfo {author} {\bibfnamefont {W.}~\bibnamefont
  {Tian}},\ and\ \bibinfo {author} {\bibfnamefont {C.}~\bibnamefont {Li}},\
  }\bibfield  {title} {\bibinfo {title} {Momentum-resolved direct observation
  of chiral phonons in elemental tellurium},\ }\href
  {https://doi.org/10.1103/5cks-j4ht} {\bibfield  {journal} {\bibinfo
  {journal} {Phys. Rev. Lett.}\ }\textbf {\bibinfo {volume} {136}},\ \bibinfo
  {pages} {246101} (\bibinfo {year} {2026}{\natexlab{b}})}\BibitemShut
  {NoStop}%
\bibitem [{\citenamefont {Luo}\ \emph {et~al.}(2023)\citenamefont {Luo},
  \citenamefont {Lin}, \citenamefont {Zhang}, \citenamefont {Chen},
  \citenamefont {Blackert}, \citenamefont {Xu}, \citenamefont {Yakobson},\ and\
  \citenamefont {Zhu}}]{science2023}%
  \BibitemOpen
  \bibfield  {author} {\bibinfo {author} {\bibfnamefont {J.}~\bibnamefont
  {Luo}}, \bibinfo {author} {\bibfnamefont {T.}~\bibnamefont {Lin}}, \bibinfo
  {author} {\bibfnamefont {J.}~\bibnamefont {Zhang}}, \bibinfo {author}
  {\bibfnamefont {X.}~\bibnamefont {Chen}}, \bibinfo {author} {\bibfnamefont
  {E.~R.}\ \bibnamefont {Blackert}}, \bibinfo {author} {\bibfnamefont
  {R.}~\bibnamefont {Xu}}, \bibinfo {author} {\bibfnamefont {B.~I.}\
  \bibnamefont {Yakobson}},\ and\ \bibinfo {author} {\bibfnamefont
  {H.}~\bibnamefont {Zhu}},\ }\bibfield  {title} {\bibinfo {title} {Large
  effective magnetic fields from chiral phonons in rare-earth halides},\ }\href
  {https://doi.org/10.1126/science.adi9601} {\bibfield  {journal} {\bibinfo
  {journal} {Science}\ }\textbf {\bibinfo {volume} {382}},\ \bibinfo {pages}
  {698} (\bibinfo {year} {2023})}\BibitemShut {NoStop}%
\bibitem [{\citenamefont {Wang}\ and\ \citenamefont
  {Tian}(2026)}]{wang2026chiralphononmagnetism}%
  \BibitemOpen
  \bibfield  {author} {\bibinfo {author} {\bibfnamefont {Y.}~\bibnamefont
  {Wang}}\ and\ \bibinfo {author} {\bibfnamefont {C.}~\bibnamefont {Tian}},\
  }\bibfield  {title} {\bibinfo {title} {Chiral phonon magnetism from localized
  {Raman} excitation},\ }\href {https://arxiv.org/abs/2611.02594} {\bibfield
  {journal} {\bibinfo  {journal} {arXiv:2611.02594}\ } (\bibinfo {year}
  {2026})}\BibitemShut {NoStop}%
\bibitem [{\citenamefont {Zhang}\ \emph {et~al.}(2025)\citenamefont {Zhang},
  \citenamefont {Peshcherenko}, \citenamefont {Yang}, \citenamefont {Ward},
  \citenamefont {Raghuvanshi}, \citenamefont {Lindsay}, \citenamefont {Felser},
  \citenamefont {Zhang}, \citenamefont {Yan},\ and\ \citenamefont
  {Miao}}]{zhang2025measurement}%
  \BibitemOpen
  \bibfield  {author} {\bibinfo {author} {\bibfnamefont {H.}~\bibnamefont
  {Zhang}}, \bibinfo {author} {\bibfnamefont {N.}~\bibnamefont {Peshcherenko}},
  \bibinfo {author} {\bibfnamefont {F.}~\bibnamefont {Yang}}, \bibinfo {author}
  {\bibfnamefont {T.~Z.}\ \bibnamefont {Ward}}, \bibinfo {author}
  {\bibfnamefont {P.}~\bibnamefont {Raghuvanshi}}, \bibinfo {author}
  {\bibfnamefont {L.}~\bibnamefont {Lindsay}}, \bibinfo {author} {\bibfnamefont
  {C.}~\bibnamefont {Felser}}, \bibinfo {author} {\bibfnamefont
  {Y.}~\bibnamefont {Zhang}}, \bibinfo {author} {\bibfnamefont {J.-Q.}\
  \bibnamefont {Yan}},\ and\ \bibinfo {author} {\bibfnamefont {H.}~\bibnamefont
  {Miao}},\ }\bibfield  {title} {\bibinfo {title} {Measurement of phonon
  angular momentum},\ }\href {https://doi.org/10.1038/s41567-025-02952-3}
  {\bibfield  {journal} {\bibinfo  {journal} {Nat. Phys.}\ }\textbf {\bibinfo
  {volume} {21}},\ \bibinfo {pages} {1387} (\bibinfo {year}
  {2025})}\BibitemShut {NoStop}%
\bibitem [{\citenamefont {Minakova}\ \emph {et~al.}(2026)\citenamefont
  {Minakova}, \citenamefont {Paiva}, \citenamefont {Frenzel}, \citenamefont
  {Spencer}, \citenamefont {Urban}, \citenamefont {Ringkamp}, \citenamefont
  {Wolf}, \citenamefont {Mussler}, \citenamefont {Juraschek},\ and\
  \citenamefont {Maehrlein}}]{minakova2026observation}%
  \BibitemOpen
  \bibfield  {author} {\bibinfo {author} {\bibfnamefont {O.}~\bibnamefont
  {Minakova}}, \bibinfo {author} {\bibfnamefont {C.}~\bibnamefont {Paiva}},
  \bibinfo {author} {\bibfnamefont {M.}~\bibnamefont {Frenzel}}, \bibinfo
  {author} {\bibfnamefont {M.~S.}\ \bibnamefont {Spencer}}, \bibinfo {author}
  {\bibfnamefont {J.~M.}\ \bibnamefont {Urban}}, \bibinfo {author}
  {\bibfnamefont {C.}~\bibnamefont {Ringkamp}}, \bibinfo {author}
  {\bibfnamefont {M.}~\bibnamefont {Wolf}}, \bibinfo {author} {\bibfnamefont
  {G.}~\bibnamefont {Mussler}}, \bibinfo {author} {\bibfnamefont {D.~M.}\
  \bibnamefont {Juraschek}},\ and\ \bibinfo {author} {\bibfnamefont {S.~F.}\
  \bibnamefont {Maehrlein}},\ }\bibfield  {title} {\bibinfo {title}
  {Observation of angular momentum transfer among crystal lattice modes},\
  }\href {https://doi.org/10.1038/s41567-026-03274-8} {\bibfield  {journal}
  {\bibinfo  {journal} {Nat. Phys.}\ }\textbf {\bibinfo {volume} {22}},\
  \bibinfo {pages} {1100} (\bibinfo {year} {2026})}\BibitemShut {NoStop}%
\bibitem [{\citenamefont {Mankowsky}\ \emph {et~al.}(2026)\citenamefont
  {Mankowsky}, \citenamefont {Zerdane}, \citenamefont {Huang}, \citenamefont
  {Sander}, \citenamefont {Liu}, \citenamefont {Babich}, \citenamefont
  {Basini}, \citenamefont {Kaur}, \citenamefont {Yang}, \citenamefont
  {Fechner}, \citenamefont {Staub},\ and\ \citenamefont
  {Lemke}}]{mankowsky2026quantifying}%
  \BibitemOpen
  \bibfield  {author} {\bibinfo {author} {\bibfnamefont {R.}~\bibnamefont
  {Mankowsky}}, \bibinfo {author} {\bibfnamefont {S.}~\bibnamefont {Zerdane}},
  \bibinfo {author} {\bibfnamefont {S.-W.}\ \bibnamefont {Huang}}, \bibinfo
  {author} {\bibfnamefont {M.}~\bibnamefont {Sander}}, \bibinfo {author}
  {\bibfnamefont {X.}~\bibnamefont {Liu}}, \bibinfo {author} {\bibfnamefont
  {D.}~\bibnamefont {Babich}}, \bibinfo {author} {\bibfnamefont
  {M.}~\bibnamefont {Basini}}, \bibinfo {author} {\bibfnamefont
  {P.}~\bibnamefont {Kaur}}, \bibinfo {author} {\bibfnamefont {J.-C.}\
  \bibnamefont {Yang}}, \bibinfo {author} {\bibfnamefont {M.}~\bibnamefont
  {Fechner}}, \bibinfo {author} {\bibfnamefont {U.}~\bibnamefont {Staub}},\
  and\ \bibinfo {author} {\bibfnamefont {H.}~\bibnamefont {Lemke}},\ }\bibfield
   {title} {\bibinfo {title} {Quantifying angular momentum of coherently driven
  circular phonons},\ }\href {https://arxiv.org/abs/2607.01841} {\bibfield
  {journal} {\bibinfo  {journal} {arXiv:2607.01841}\ } (\bibinfo {year}
  {2026})}\BibitemShut {NoStop}%
\bibitem [{\citenamefont {Yaniv}\ \emph {et~al.}(2026)\citenamefont {Yaniv},
  \citenamefont {Chaudhary}, \citenamefont {Paiva},\ and\ \citenamefont
  {Juraschek}}]{Yaniv2026Hall}%
  \BibitemOpen
  \bibfield  {author} {\bibinfo {author} {\bibfnamefont {O.}~\bibnamefont
  {Yaniv}}, \bibinfo {author} {\bibfnamefont {S.}~\bibnamefont {Chaudhary}},
  \bibinfo {author} {\bibfnamefont {C.}~\bibnamefont {Paiva}},\ and\ \bibinfo
  {author} {\bibfnamefont {D.~M.}\ \bibnamefont {Juraschek}},\ }\href
  {https://arxiv.org/abs/2611.15761} {\bibinfo {title} {Chiral-phonon-induced
  anomalous {Hall} effect in bilayer {MoSe$_2$}}} (\bibinfo {year} {2026}),\
  \Eprint {https://arxiv.org/abs/2611.15761} {arXiv:2611.15761} \BibitemShut
  {NoStop}%
\bibitem [{\citenamefont {Naaman}\ and\ \citenamefont
  {Paltiel}(2026)}]{adma.202523675}%
  \BibitemOpen
  \bibfield  {author} {\bibinfo {author} {\bibfnamefont {R.}~\bibnamefont
  {Naaman}}\ and\ \bibinfo {author} {\bibfnamefont {Y.}~\bibnamefont
  {Paltiel}},\ }\bibfield  {title} {\bibinfo {title} {Why is the mechanism
  underlying the chiral-induced selectivity effect still challenging?},\ }\href
  {https://doi.org/10.1002/adma.202523675} {\bibfield  {journal} {\bibinfo
  {journal} {Adv. Mater.}\ ,\ \bibinfo {pages} {e23675}} (\bibinfo {year}
  {2026})}\BibitemShut {NoStop}%
\bibitem [{\citenamefont {Foo}\ \emph {et~al.}(2025)\citenamefont {Foo},
  \citenamefont {Kermiche}, \citenamefont {Chowdhury}, \citenamefont {Aiello},\
  and\ \citenamefont {Smith}}]{Mind.0244306}%
  \BibitemOpen
  \bibfield  {author} {\bibinfo {author} {\bibfnamefont {Y.~X.}\ \bibnamefont
  {Foo}}, \bibinfo {author} {\bibfnamefont {A.}~\bibnamefont {Kermiche}},
  \bibinfo {author} {\bibfnamefont {F.~T.}\ \bibnamefont {Chowdhury}}, \bibinfo
  {author} {\bibfnamefont {C.~D.}\ \bibnamefont {Aiello}},\ and\ \bibinfo
  {author} {\bibfnamefont {L.~D.}\ \bibnamefont {Smith}},\ }\bibfield  {title}
  {\bibinfo {title} {Mind the gap: From resolving theoretical foundations of
  chiral(ity)-induced spin selectivity to pioneering implementations in quantum
  sensing},\ }\href {https://doi.org/10.1063/5.0244306} {\bibfield  {journal}
  {\bibinfo  {journal} {Chem. Phys. Rev.}\ }\textbf {\bibinfo {volume} {6}},\
  \bibinfo {pages} {031306} (\bibinfo {year} {2025})}\BibitemShut {NoStop}%
\bibitem [{\citenamefont {Nuomin}\ \emph
  {et~al.}(2026{\natexlab{a}})\citenamefont {Nuomin}, \citenamefont
  {Charyshnikova}, \citenamefont {Song}, \citenamefont {Sun}, \citenamefont
  {Nabei}, \citenamefont {Singh}, \citenamefont {Terai}, \citenamefont {Zhang},
  \citenamefont {Sun},\ and\ \citenamefont
  {Beratan}}]{annurev-physchem-083122-125320}%
  \BibitemOpen
  \bibfield  {author} {\bibinfo {author} {\bibfnamefont {H.}~\bibnamefont
  {Nuomin}}, \bibinfo {author} {\bibfnamefont {Z.}~\bibnamefont
  {Charyshnikova}}, \bibinfo {author} {\bibfnamefont {F.-F.}\ \bibnamefont
  {Song}}, \bibinfo {author} {\bibfnamefont {R.}~\bibnamefont {Sun}}, \bibinfo
  {author} {\bibfnamefont {Y.}~\bibnamefont {Nabei}}, \bibinfo {author}
  {\bibfnamefont {N.}~\bibnamefont {Singh}}, \bibinfo {author} {\bibfnamefont
  {K.}~\bibnamefont {Terai}}, \bibinfo {author} {\bibfnamefont
  {P.}~\bibnamefont {Zhang}}, \bibinfo {author} {\bibfnamefont
  {D.}~\bibnamefont {Sun}},\ and\ \bibinfo {author} {\bibfnamefont {D.~N.}\
  \bibnamefont {Beratan}},\ }\bibfield  {title} {\bibinfo {title} {Theories of
  chiral-induced spin selectivity: A pedagogical overview},\ }\href
  {https://doi.org/10.1146/annurev-physchem-083122-125320} {\bibfield
  {journal} {\bibinfo  {journal} {Annu. Rev. Phys. Chem.}\ }\textbf {\bibinfo
  {volume} {77}},\ \bibinfo {pages} {513} (\bibinfo {year}
  {2026}{\natexlab{a}})}\BibitemShut {NoStop}%
\bibitem [{\citenamefont {G{\"o}hler}\ \emph {et~al.}(2011)\citenamefont
  {G{\"o}hler}, \citenamefont {Hamelbeck}, \citenamefont {Markus},
  \citenamefont {Kettner}, \citenamefont {Hanne}, \citenamefont {Vager},
  \citenamefont {Naaman},\ and\ \citenamefont {Zacharias}}]{science.1199339}%
  \BibitemOpen
  \bibfield  {author} {\bibinfo {author} {\bibfnamefont {B.}~\bibnamefont
  {G{\"o}hler}}, \bibinfo {author} {\bibfnamefont {V.}~\bibnamefont
  {Hamelbeck}}, \bibinfo {author} {\bibfnamefont {T.~Z.}\ \bibnamefont
  {Markus}}, \bibinfo {author} {\bibfnamefont {M.}~\bibnamefont {Kettner}},
  \bibinfo {author} {\bibfnamefont {G.~F.}\ \bibnamefont {Hanne}}, \bibinfo
  {author} {\bibfnamefont {Z.}~\bibnamefont {Vager}}, \bibinfo {author}
  {\bibfnamefont {R.}~\bibnamefont {Naaman}},\ and\ \bibinfo {author}
  {\bibfnamefont {H.}~\bibnamefont {Zacharias}},\ }\bibfield  {title} {\bibinfo
  {title} {Spin selectivity in electron transmission through self-assembled
  monolayers of double-stranded {DNA}},\ }\href
  {https://doi.org/10.1126/science.1199339} {\bibfield  {journal} {\bibinfo
  {journal} {Science}\ }\textbf {\bibinfo {volume} {331}},\ \bibinfo {pages}
  {894} (\bibinfo {year} {2011})}\BibitemShut {NoStop}%
\bibitem [{\citenamefont {Ray}\ \emph {et~al.}(1999)\citenamefont {Ray},
  \citenamefont {Ananthavel}, \citenamefont {Waldeck},\ and\ \citenamefont
  {Naaman}}]{science.283.5403.814}%
  \BibitemOpen
  \bibfield  {author} {\bibinfo {author} {\bibfnamefont {K.}~\bibnamefont
  {Ray}}, \bibinfo {author} {\bibfnamefont {S.~P.}\ \bibnamefont {Ananthavel}},
  \bibinfo {author} {\bibfnamefont {D.~H.}\ \bibnamefont {Waldeck}},\ and\
  \bibinfo {author} {\bibfnamefont {R.}~\bibnamefont {Naaman}},\ }\bibfield
  {title} {\bibinfo {title} {Asymmetric scattering of polarized electrons by
  organized organic films of chiral molecules},\ }\href
  {https://doi.org/10.1126/science.283.5403.814} {\bibfield  {journal}
  {\bibinfo  {journal} {Science}\ }\textbf {\bibinfo {volume} {283}},\ \bibinfo
  {pages} {814} (\bibinfo {year} {1999})}\BibitemShut {NoStop}%
\bibitem [{\citenamefont {Sala}\ \emph {et~al.}(2026)\citenamefont {Sala},
  \citenamefont {Behera}, \citenamefont {Roy~Karmakar}, \citenamefont {Moioli},
  \citenamefont {Martinazzo},\ and\ \citenamefont
  {Cococcioni}}]{10.1039/d5nr04557f}%
  \BibitemOpen
  \bibfield  {author} {\bibinfo {author} {\bibfnamefont {R.}~\bibnamefont
  {Sala}}, \bibinfo {author} {\bibfnamefont {S.~K.}\ \bibnamefont {Behera}},
  \bibinfo {author} {\bibfnamefont {A.}~\bibnamefont {Roy~Karmakar}}, \bibinfo
  {author} {\bibfnamefont {M.}~\bibnamefont {Moioli}}, \bibinfo {author}
  {\bibfnamefont {R.}~\bibnamefont {Martinazzo}},\ and\ \bibinfo {author}
  {\bibfnamefont {M.}~\bibnamefont {Cococcioni}},\ }\bibfield  {title}
  {\bibinfo {title} {Spin--orbit coupling and beyond in chiral-induced spin
  selectivity},\ }\href {https://doi.org/10.1039/d5nr04557f} {\bibfield
  {journal} {\bibinfo  {journal} {Nanoscale}\ }\textbf {\bibinfo {volume}
  {18}},\ \bibinfo {pages} {9994} (\bibinfo {year} {2026})}\BibitemShut
  {NoStop}%
\bibitem [{\citenamefont {Evers}\ \emph {et~al.}(2022)\citenamefont {Evers},
  \citenamefont {Aharony}, \citenamefont {Bar-Gill}, \citenamefont
  {Entin-Wohlman}, \citenamefont {Hedeg{\aa}rd}, \citenamefont {Hod},
  \citenamefont {Jelinek}, \citenamefont {Kamieniarz}, \citenamefont
  {Lemeshko}, \citenamefont {Michaeli}, \citenamefont {Mujica}, \citenamefont
  {Naaman}, \citenamefont {Paltiel}, \citenamefont {Refaely-Abramson},
  \citenamefont {Tal}, \citenamefont {Thijssen}, \citenamefont {Thoss},
  \citenamefont {van Ruitenbeek}, \citenamefont {Venkataraman}, \citenamefont
  {Waldeck}, \citenamefont {Yan},\ and\ \citenamefont
  {Kronik}}]{evers2022theory}%
  \BibitemOpen
  \bibfield  {author} {\bibinfo {author} {\bibfnamefont {F.}~\bibnamefont
  {Evers}}, \bibinfo {author} {\bibfnamefont {A.}~\bibnamefont {Aharony}},
  \bibinfo {author} {\bibfnamefont {N.}~\bibnamefont {Bar-Gill}}, \bibinfo
  {author} {\bibfnamefont {O.}~\bibnamefont {Entin-Wohlman}}, \bibinfo {author}
  {\bibfnamefont {P.}~\bibnamefont {Hedeg{\aa}rd}}, \bibinfo {author}
  {\bibfnamefont {O.}~\bibnamefont {Hod}}, \bibinfo {author} {\bibfnamefont
  {P.}~\bibnamefont {Jelinek}}, \bibinfo {author} {\bibfnamefont
  {G.}~\bibnamefont {Kamieniarz}}, \bibinfo {author} {\bibfnamefont
  {M.}~\bibnamefont {Lemeshko}}, \bibinfo {author} {\bibfnamefont
  {K.}~\bibnamefont {Michaeli}}, \bibinfo {author} {\bibfnamefont
  {V.}~\bibnamefont {Mujica}}, \bibinfo {author} {\bibfnamefont
  {R.}~\bibnamefont {Naaman}}, \bibinfo {author} {\bibfnamefont
  {Y.}~\bibnamefont {Paltiel}}, \bibinfo {author} {\bibfnamefont
  {S.}~\bibnamefont {Refaely-Abramson}}, \bibinfo {author} {\bibfnamefont
  {O.}~\bibnamefont {Tal}}, \bibinfo {author} {\bibfnamefont {J.}~\bibnamefont
  {Thijssen}}, \bibinfo {author} {\bibfnamefont {M.}~\bibnamefont {Thoss}},
  \bibinfo {author} {\bibfnamefont {J.~M.}\ \bibnamefont {van Ruitenbeek}},
  \bibinfo {author} {\bibfnamefont {L.}~\bibnamefont {Venkataraman}}, \bibinfo
  {author} {\bibfnamefont {D.~H.}\ \bibnamefont {Waldeck}}, \bibinfo {author}
  {\bibfnamefont {B.}~\bibnamefont {Yan}},\ and\ \bibinfo {author}
  {\bibfnamefont {L.}~\bibnamefont {Kronik}},\ }\bibfield  {title} {\bibinfo
  {title} {Theory of chirality induced spin selectivity: Progress and
  challenges},\ }\href {https://doi.org/10.1002/adma.202106629} {\bibfield
  {journal} {\bibinfo  {journal} {Adv. Mater.}\ }\textbf {\bibinfo {volume}
  {34}},\ \bibinfo {pages} {2106629} (\bibinfo {year} {2022})}\BibitemShut
  {NoStop}%
\bibitem [{\citenamefont {Liu}\ \emph {et~al.}(2021)\citenamefont {Liu},
  \citenamefont {Xiao}, \citenamefont {Koo},\ and\ \citenamefont
  {Yan}}]{liu2021chirality}%
  \BibitemOpen
  \bibfield  {author} {\bibinfo {author} {\bibfnamefont {Y.}~\bibnamefont
  {Liu}}, \bibinfo {author} {\bibfnamefont {J.}~\bibnamefont {Xiao}}, \bibinfo
  {author} {\bibfnamefont {J.}~\bibnamefont {Koo}},\ and\ \bibinfo {author}
  {\bibfnamefont {B.}~\bibnamefont {Yan}},\ }\bibfield  {title} {\bibinfo
  {title} {Chirality-driven topological electronic structure of {DNA}-like
  materials},\ }\href {https://doi.org/10.1038/s41563-021-00924-5} {\bibfield
  {journal} {\bibinfo  {journal} {Nat. Mater.}\ }\textbf {\bibinfo {volume}
  {20}},\ \bibinfo {pages} {638} (\bibinfo {year} {2021})}\BibitemShut
  {NoStop}%
\bibitem [{\citenamefont {Guo}\ and\ \citenamefont
  {Sun}(2012)}]{PhysRevLett.108.218102}%
  \BibitemOpen
  \bibfield  {author} {\bibinfo {author} {\bibfnamefont {A.-M.}\ \bibnamefont
  {Guo}}\ and\ \bibinfo {author} {\bibfnamefont {Q.-F.}\ \bibnamefont {Sun}},\
  }\bibfield  {title} {\bibinfo {title} {Spin-selective transport of electrons
  in {DNA} double helix},\ }\href
  {https://doi.org/10.1103/PhysRevLett.108.218102} {\bibfield  {journal}
  {\bibinfo  {journal} {Phys. Rev. Lett.}\ }\textbf {\bibinfo {volume} {108}},\
  \bibinfo {pages} {218102} (\bibinfo {year} {2012})}\BibitemShut {NoStop}%
\bibitem [{\citenamefont {Nuomin}\ \emph
  {et~al.}(2026{\natexlab{b}})\citenamefont {Nuomin}, \citenamefont {Song},
  \citenamefont {Zhang}, \citenamefont {Sun},\ and\ \citenamefont
  {Beratan}}]{nuomin2026current}%
  \BibitemOpen
  \bibfield  {author} {\bibinfo {author} {\bibfnamefont {H.}~\bibnamefont
  {Nuomin}}, \bibinfo {author} {\bibfnamefont {F.-F.}\ \bibnamefont {Song}},
  \bibinfo {author} {\bibfnamefont {P.}~\bibnamefont {Zhang}}, \bibinfo
  {author} {\bibfnamefont {D.}~\bibnamefont {Sun}},\ and\ \bibinfo {author}
  {\bibfnamefont {D.~N.}\ \bibnamefont {Beratan}},\ }\bibfield  {title}
  {\bibinfo {title} {The properties of current induced chiral phonons
  recapitulate the characteristics of the {CISS} effect},\ }\href
  {https://doi.org/10.1021/acs.jpclett.6c00793} {\bibfield  {journal} {\bibinfo
   {journal} {J. Phys. Chem. Lett.}\ }\textbf {\bibinfo {volume} {17}},\
  \bibinfo {pages} {5191} (\bibinfo {year} {2026}{\natexlab{b}})}\BibitemShut
  {NoStop}%
\bibitem [{\citenamefont {Acharya}\ \emph {et~al.}(2026)\citenamefont
  {Acharya}, \citenamefont {Jackson},\ and\ \citenamefont {van
  Schilfgaarde}}]{acharya2026current}%
  \BibitemOpen
  \bibfield  {author} {\bibinfo {author} {\bibfnamefont {S.}~\bibnamefont
  {Acharya}}, \bibinfo {author} {\bibfnamefont {J.}~\bibnamefont {Jackson}},\
  and\ \bibinfo {author} {\bibfnamefont {M.}~\bibnamefont {van Schilfgaarde}},\
  }\bibfield  {title} {\bibinfo {title} {Current selects the helicity of a
  chiral phonon},\ }\href {https://arxiv.org/abs/2610.05714} {\bibfield
  {journal} {\bibinfo  {journal} {arXiv:2610.05714}\ } (\bibinfo {year}
  {2026})}\BibitemShut {NoStop}%
\bibitem [{\citenamefont {Zhang}\ \emph {et~al.}(2026)\citenamefont {Zhang},
  \citenamefont {Upadhyay}, \citenamefont {Han}, \citenamefont {Levy},\ and\
  \citenamefont {Dou}}]{zhang2026additive}%
  \BibitemOpen
  \bibfield  {author} {\bibinfo {author} {\bibfnamefont {S.-Q.}\ \bibnamefont
  {Zhang}}, \bibinfo {author} {\bibfnamefont {V.}~\bibnamefont {Upadhyay}},
  \bibinfo {author} {\bibfnamefont {J.}~\bibnamefont {Han}}, \bibinfo {author}
  {\bibfnamefont {A.}~\bibnamefont {Levy}},\ and\ \bibinfo {author}
  {\bibfnamefont {W.}~\bibnamefont {Dou}},\ }\bibfield  {title} {\bibinfo
  {title} {Phonon chirality as an additive control of {CISS}: a
  symmetry-protected law},\ }\href {https://arxiv.org/abs/2609.21198}
  {\bibfield  {journal} {\bibinfo  {journal} {arXiv:2609.21198}\ } (\bibinfo
  {year} {2026})}\BibitemShut {NoStop}%
\bibitem [{\citenamefont {Kondou}\ \emph {et~al.}(2022)\citenamefont {Kondou},
  \citenamefont {Shiga}, \citenamefont {Sakamoto}, \citenamefont {Inuzuka},
  \citenamefont {Nihonyanagi}, \citenamefont {Araoka}, \citenamefont
  {Kobayashi}, \citenamefont {Miwa}, \citenamefont {Miyajima},\ and\
  \citenamefont {Otani}}]{10.1021/jacs.2c00496}%
  \BibitemOpen
  \bibfield  {author} {\bibinfo {author} {\bibfnamefont {K.}~\bibnamefont
  {Kondou}}, \bibinfo {author} {\bibfnamefont {M.}~\bibnamefont {Shiga}},
  \bibinfo {author} {\bibfnamefont {S.}~\bibnamefont {Sakamoto}}, \bibinfo
  {author} {\bibfnamefont {H.}~\bibnamefont {Inuzuka}}, \bibinfo {author}
  {\bibfnamefont {A.}~\bibnamefont {Nihonyanagi}}, \bibinfo {author}
  {\bibfnamefont {F.}~\bibnamefont {Araoka}}, \bibinfo {author} {\bibfnamefont
  {M.}~\bibnamefont {Kobayashi}}, \bibinfo {author} {\bibfnamefont
  {S.}~\bibnamefont {Miwa}}, \bibinfo {author} {\bibfnamefont {D.}~\bibnamefont
  {Miyajima}},\ and\ \bibinfo {author} {\bibfnamefont {Y.}~\bibnamefont
  {Otani}},\ }\bibfield  {title} {\bibinfo {title} {Chirality-induced
  magnetoresistance due to thermally driven spin polarization},\ }\href
  {https://doi.org/10.1021/jacs.2c00496} {\bibfield  {journal} {\bibinfo
  {journal} {J. Am. Chem. Soc.}\ }\textbf {\bibinfo {volume} {144}},\ \bibinfo
  {pages} {7302} (\bibinfo {year} {2022})}\BibitemShut {NoStop}%
\bibitem [{\citenamefont {Liu}\ \emph {et~al.}(2024)\citenamefont {Liu},
  \citenamefont {Du},\ and\ \citenamefont {Xie}}]{PhysRevB.110.205422}%
  \BibitemOpen
  \bibfield  {author} {\bibinfo {author} {\bibfnamefont {X.}~\bibnamefont
  {Liu}}, \bibinfo {author} {\bibfnamefont {M.}~\bibnamefont {Du}},\ and\
  \bibinfo {author} {\bibfnamefont {S.}~\bibnamefont {Xie}},\ }\bibfield
  {title} {\bibinfo {title} {Current-in-plane spin polarization and
  magnetoresistance in a chiral device},\ }\href
  {https://doi.org/10.1103/PhysRevB.110.205422} {\bibfield  {journal} {\bibinfo
   {journal} {Phys. Rev. B}\ }\textbf {\bibinfo {volume} {110}},\ \bibinfo
  {pages} {205422} (\bibinfo {year} {2024})}\BibitemShut {NoStop}%
\bibitem [{\citenamefont {D'Amato}\ and\ \citenamefont
  {Pastawski}(1990)}]{PhysRevB.41.7411}%
  \BibitemOpen
  \bibfield  {author} {\bibinfo {author} {\bibfnamefont {J.~L.}\ \bibnamefont
  {D'Amato}}\ and\ \bibinfo {author} {\bibfnamefont {H.~M.}\ \bibnamefont
  {Pastawski}},\ }\bibfield  {title} {\bibinfo {title} {Conductance of a
  disordered linear chain including inelastic scattering events},\ }\href
  {https://doi.org/10.1103/PhysRevB.41.7411} {\bibfield  {journal} {\bibinfo
  {journal} {Phys. Rev. B}\ }\textbf {\bibinfo {volume} {41}},\ \bibinfo
  {pages} {7411} (\bibinfo {year} {1990})}\BibitemShut {NoStop}%
\bibitem [{\citenamefont {B{\"u}ttiker}(1985)}]{PhysRevB.32.1846}%
  \BibitemOpen
  \bibfield  {author} {\bibinfo {author} {\bibfnamefont {M.}~\bibnamefont
  {B{\"u}ttiker}},\ }\bibfield  {title} {\bibinfo {title} {Small normal-metal
  loop coupled to an electron reservoir},\ }\href
  {https://doi.org/10.1103/PhysRevB.32.1846} {\bibfield  {journal} {\bibinfo
  {journal} {Phys. Rev. B}\ }\textbf {\bibinfo {volume} {32}},\ \bibinfo
  {pages} {1846(R)} (\bibinfo {year} {1985})}\BibitemShut {NoStop}%
\bibitem [{\citenamefont {Wan}\ \emph {et~al.}(2025)\citenamefont {Wan},
  \citenamefont {Liu},\ and\ \citenamefont {Sun}}]{8vs2-jvc4}%
  \BibitemOpen
  \bibfield  {author} {\bibinfo {author} {\bibfnamefont {Y.-H.}\ \bibnamefont
  {Wan}}, \bibinfo {author} {\bibfnamefont {P.-Y.}\ \bibnamefont {Liu}},\ and\
  \bibinfo {author} {\bibfnamefont {Q.-F.}\ \bibnamefont {Sun}},\ }\bibfield
  {title} {\bibinfo {title} {Quantum anomalous {Hall} effect in ferromagnetic
  metals},\ }\href {https://doi.org/10.1103/8vs2-jvc4} {\bibfield  {journal}
  {\bibinfo  {journal} {Phys. Rev. Lett.}\ }\textbf {\bibinfo {volume} {135}},\
  \bibinfo {pages} {186302} (\bibinfo {year} {2025})}\BibitemShut {NoStop}%
\bibitem [{\citenamefont {Garanin}\ and\ \citenamefont
  {Chudnovsky}(2015)}]{PhysRevB.92.024421}%
  \BibitemOpen
  \bibfield  {author} {\bibinfo {author} {\bibfnamefont {D.~A.}\ \bibnamefont
  {Garanin}}\ and\ \bibinfo {author} {\bibfnamefont {E.~M.}\ \bibnamefont
  {Chudnovsky}},\ }\bibfield  {title} {\bibinfo {title} {Angular momentum in
  spin-phonon processes},\ }\href {https://doi.org/10.1103/PhysRevB.92.024421}
  {\bibfield  {journal} {\bibinfo  {journal} {Phys. Rev. B}\ }\textbf {\bibinfo
  {volume} {92}},\ \bibinfo {pages} {024421} (\bibinfo {year}
  {2015})}\BibitemShut {NoStop}%
\bibitem [{SM()}]{SM}%
  \BibitemOpen
  \href@noop {} {\bibinfo {title} {{See Supplemental Material for the
  Hamiltonian and self-energy of the CVL, details of the transmission
  properties, and the robustness of the readout regime, which also contains
  Refs.~\cite{Chen2026OAM, PhysRevB.110.205422, PhysRevLett.108.218102,
  PhysRevB.93.075407, PhysRevB.92.024421} }}}\BibitemShut {NoStop}%
\bibitem [{met()}]{metal-linewidth}%
  \BibitemOpen
  \href@noop {} {\bibinfo {title} {{For the nonmagnetic metallic electrodes, we
  set the spin-independent retarded self-energies to
  $\Sigma_{L/R}^{r}=-1.5\mathrm{i}$
  eV~\cite{PhysRevB.110.205422}.}}}\BibitemShut {Stop}%
\bibitem [{\citenamefont {Pastawski}\ \emph {et~al.}(2002)\citenamefont
  {Pastawski}, \citenamefont {{Foa Torres}},\ and\ \citenamefont
  {Medina}}]{PASTAWSKI2002257}%
  \BibitemOpen
  \bibfield  {author} {\bibinfo {author} {\bibfnamefont {H.~M.}\ \bibnamefont
  {Pastawski}}, \bibinfo {author} {\bibfnamefont {L.~E.~F.}\ \bibnamefont {{Foa
  Torres}}},\ and\ \bibinfo {author} {\bibfnamefont {E.}~\bibnamefont
  {Medina}},\ }\bibfield  {title} {\bibinfo {title} {Electron--phonon
  interaction and electronic decoherence in molecular conductors},\ }\href
  {https://doi.org/10.1016/S0301-0104(02)00565-7} {\bibfield  {journal}
  {\bibinfo  {journal} {Chem. Phys.}\ }\textbf {\bibinfo {volume} {281}},\
  \bibinfo {pages} {257} (\bibinfo {year} {2002})}\BibitemShut {NoStop}%
\bibitem [{\citenamefont {Nozaki}\ \emph {et~al.}(2012)\citenamefont {Nozaki},
  \citenamefont {Gomes~da Rocha}, \citenamefont {Pastawski},\ and\
  \citenamefont {Cuniberti}}]{PhysRevB.85.155327}%
  \BibitemOpen
  \bibfield  {author} {\bibinfo {author} {\bibfnamefont {D.}~\bibnamefont
  {Nozaki}}, \bibinfo {author} {\bibfnamefont {C.}~\bibnamefont {Gomes~da
  Rocha}}, \bibinfo {author} {\bibfnamefont {H.~M.}\ \bibnamefont
  {Pastawski}},\ and\ \bibinfo {author} {\bibfnamefont {G.}~\bibnamefont
  {Cuniberti}},\ }\bibfield  {title} {\bibinfo {title} {Disorder and dephasing
  effects on electron transport through conjugated molecular wires in molecular
  junctions},\ }\href {https://doi.org/10.1103/PhysRevB.85.155327} {\bibfield
  {journal} {\bibinfo  {journal} {Phys. Rev. B}\ }\textbf {\bibinfo {volume}
  {85}},\ \bibinfo {pages} {155327} (\bibinfo {year} {2012})}\BibitemShut
  {NoStop}%
\bibitem [{\citenamefont {Serre}(1977)}]{Serre1977}%
  \BibitemOpen
  \bibfield  {author} {\bibinfo {author} {\bibfnamefont {J.-P.}\ \bibnamefont
  {Serre}},\ }\href {https://doi.org/10.1007/978-1-4684-9458-7} {\emph
  {\bibinfo {title} {Linear Representations of Finite Groups}}}\ (\bibinfo
  {publisher} {Springer},\ \bibinfo {address} {New York},\ \bibinfo {year}
  {1977})\BibitemShut {NoStop}%
\bibitem [{\citenamefont {Horadam}(2007)}]{Horadam2007}%
  \BibitemOpen
  \bibfield  {author} {\bibinfo {author} {\bibfnamefont {K.~J.}\ \bibnamefont
  {Horadam}},\ }\href@noop {} {\emph {\bibinfo {title} {Hadamard Matrices and
  Their Applications}}}\ (\bibinfo  {publisher} {Princeton University Press},\
  \bibinfo {address} {Princeton, NJ},\ \bibinfo {year} {2007})\BibitemShut
  {NoStop}%
\bibitem [{\citenamefont {Jean}\ and\ \citenamefont
  {Sanvito}(2006)}]{PhysRevB.73.094433}%
  \BibitemOpen
  \bibfield  {author} {\bibinfo {author} {\bibfnamefont {N.}~\bibnamefont
  {Jean}}\ and\ \bibinfo {author} {\bibfnamefont {S.}~\bibnamefont {Sanvito}},\
  }\bibfield  {title} {\bibinfo {title} {Inelastic transport in molecular spin
  valves: Calculations using the tight-binding {Su-Schrieffer-Heeger} model},\
  }\href {https://doi.org/10.1103/PhysRevB.73.094433} {\bibfield  {journal}
  {\bibinfo  {journal} {Phys. Rev. B}\ }\textbf {\bibinfo {volume} {73}},\
  \bibinfo {pages} {094433} (\bibinfo {year} {2006})}\BibitemShut {NoStop}%
\bibitem [{\citenamefont {De~Rosa}\ \emph {et~al.}(2020)\citenamefont
  {De~Rosa}, \citenamefont {Scoti}, \citenamefont {Di~Girolamo}, \citenamefont
  {de~Ballesteros}, \citenamefont {Auriemma},\ and\ \citenamefont
  {Malafronte}}]{Polymorphism}%
  \BibitemOpen
  \bibfield  {author} {\bibinfo {author} {\bibfnamefont {C.}~\bibnamefont
  {De~Rosa}}, \bibinfo {author} {\bibfnamefont {M.}~\bibnamefont {Scoti}},
  \bibinfo {author} {\bibfnamefont {R.}~\bibnamefont {Di~Girolamo}}, \bibinfo
  {author} {\bibfnamefont {O.~R.}\ \bibnamefont {de~Ballesteros}}, \bibinfo
  {author} {\bibfnamefont {F.}~\bibnamefont {Auriemma}},\ and\ \bibinfo
  {author} {\bibfnamefont {A.}~\bibnamefont {Malafronte}},\ }\bibfield  {title}
  {\bibinfo {title} {Polymorphism in polymers: A tool to tailor material's
  properties},\ }\href {https://doi.org/10.1002/pcr2.10101} {\bibfield
  {journal} {\bibinfo  {journal} {Polym. Cryst.}\ }\textbf {\bibinfo {volume}
  {3}},\ \bibinfo {pages} {e10101} (\bibinfo {year} {2020})}\BibitemShut
  {NoStop}%
\bibitem [{\citenamefont {Matityahu}\ \emph {et~al.}(2016)\citenamefont
  {Matityahu}, \citenamefont {Utsumi}, \citenamefont {Aharony}, \citenamefont
  {Entin-Wohlman},\ and\ \citenamefont {Balseiro}}]{PhysRevB.93.075407}%
  \BibitemOpen
  \bibfield  {author} {\bibinfo {author} {\bibfnamefont {S.}~\bibnamefont
  {Matityahu}}, \bibinfo {author} {\bibfnamefont {Y.}~\bibnamefont {Utsumi}},
  \bibinfo {author} {\bibfnamefont {A.}~\bibnamefont {Aharony}}, \bibinfo
  {author} {\bibfnamefont {O.}~\bibnamefont {Entin-Wohlman}},\ and\ \bibinfo
  {author} {\bibfnamefont {C.~A.}\ \bibnamefont {Balseiro}},\ }\bibfield
  {title} {\bibinfo {title} {Spin-dependent transport through a chiral molecule
  in the presence of spin-orbit interaction and nonunitary effects},\ }\href
  {https://doi.org/10.1103/PhysRevB.93.075407} {\bibfield  {journal} {\bibinfo
  {journal} {Phys. Rev. B}\ }\textbf {\bibinfo {volume} {93}},\ \bibinfo
  {pages} {075407} (\bibinfo {year} {2016})}\BibitemShut {NoStop}%
\bibitem [{\citenamefont {Wang}\ \emph {et~al.}(2026)\citenamefont {Wang},
  \citenamefont {Du}, \citenamefont {Liu}, \citenamefont {Ren}, \citenamefont
  {Xie}, \citenamefont {Timm}, \citenamefont {Wang},\ and\ \citenamefont
  {Hu}}]{l56v-mspq}%
  \BibitemOpen
  \bibfield  {author} {\bibinfo {author} {\bibfnamefont {Y.}~\bibnamefont
  {Wang}}, \bibinfo {author} {\bibfnamefont {W.~B.}\ \bibnamefont {Du}},
  \bibinfo {author} {\bibfnamefont {X.}~\bibnamefont {Liu}}, \bibinfo {author}
  {\bibfnamefont {J.~F.}\ \bibnamefont {Ren}}, \bibinfo {author} {\bibfnamefont
  {S.~J.}\ \bibnamefont {Xie}}, \bibinfo {author} {\bibfnamefont
  {C.}~\bibnamefont {Timm}}, \bibinfo {author} {\bibfnamefont {C.~K.}\
  \bibnamefont {Wang}},\ and\ \bibinfo {author} {\bibfnamefont {G.~C.}\
  \bibnamefont {Hu}},\ }\bibfield  {title} {\bibinfo {title} {Mechanical
  modulation of spin-polarized transport in chiral molecular junctions},\
  }\href {https://doi.org/10.1103/l56v-mspq} {\bibfield  {journal} {\bibinfo
  {journal} {Phys. Rev. B}\ }\textbf {\bibinfo {volume} {113}},\ \bibinfo
  {pages} {104416} (\bibinfo {year} {2026})}\BibitemShut {NoStop}%
\bibitem [{\citenamefont {Jindal}\ \emph {et~al.}(2026)\citenamefont {Jindal},
  \citenamefont {Janik},\ and\ \citenamefont {Milner}}]{jindal2026dft}%
  \BibitemOpen
  \bibfield  {author} {\bibinfo {author} {\bibfnamefont {V.}~\bibnamefont
  {Jindal}}, \bibinfo {author} {\bibfnamefont {M.~J.}\ \bibnamefont {Janik}},\
  and\ \bibinfo {author} {\bibfnamefont {S.~T.}\ \bibnamefont {Milner}},\
  }\bibfield  {title} {\bibinfo {title} {{DFT} parameterized tight-binding
  model predicts charge transport in amorphous semiconducting polymers},\
  }\href {https://doi.org/10.1038/s41524-026-02209-4} {\bibfield  {journal}
  {\bibinfo  {journal} {npj Comput. Mater.}\ }\textbf {\bibinfo {volume}
  {12}},\ \bibinfo {pages} {351} (\bibinfo {year} {2026})}\BibitemShut
  {NoStop}%
\bibitem [{\citenamefont {Brown-Altvater}\ \emph {et~al.}(2020)\citenamefont
  {Brown-Altvater}, \citenamefont {Antonius}, \citenamefont {Rangel},
  \citenamefont {Giantomassi}, \citenamefont {Draxl}, \citenamefont {Gonze},
  \citenamefont {Louie},\ and\ \citenamefont {Neaton}}]{PhysRevB.101.165102}%
  \BibitemOpen
  \bibfield  {author} {\bibinfo {author} {\bibfnamefont {F.}~\bibnamefont
  {Brown-Altvater}}, \bibinfo {author} {\bibfnamefont {G.}~\bibnamefont
  {Antonius}}, \bibinfo {author} {\bibfnamefont {T.}~\bibnamefont {Rangel}},
  \bibinfo {author} {\bibfnamefont {M.}~\bibnamefont {Giantomassi}}, \bibinfo
  {author} {\bibfnamefont {C.}~\bibnamefont {Draxl}}, \bibinfo {author}
  {\bibfnamefont {X.}~\bibnamefont {Gonze}}, \bibinfo {author} {\bibfnamefont
  {S.~G.}\ \bibnamefont {Louie}},\ and\ \bibinfo {author} {\bibfnamefont
  {J.~B.}\ \bibnamefont {Neaton}},\ }\bibfield  {title} {\bibinfo {title} {Band
  gap renormalization, carrier mobilities, and the electron-phonon self-energy
  in crystalline naphthalene},\ }\href
  {https://doi.org/10.1103/PhysRevB.101.165102} {\bibfield  {journal} {\bibinfo
   {journal} {Phys. Rev. B}\ }\textbf {\bibinfo {volume} {101}},\ \bibinfo
  {pages} {165102} (\bibinfo {year} {2020})}\BibitemShut {NoStop}%
\bibitem [{\citenamefont {Lowe}\ \emph {et~al.}(2026)\citenamefont {Lowe},
  \citenamefont {Field}, \citenamefont {Kumar}, \citenamefont {Moreno~Cerrada},
  \citenamefont {Stetsovych}, \citenamefont {Ceddia}, \citenamefont {Solé},
  \citenamefont {Domínguez-Celorrio}, \citenamefont {Hellerstedt},
  \citenamefont {Griffin}, \citenamefont {Jelínek},\ and\ \citenamefont
  {Schiffrin}}]{Atomic-Scale}%
  \BibitemOpen
  \bibfield  {author} {\bibinfo {author} {\bibfnamefont {B.}~\bibnamefont
  {Lowe}}, \bibinfo {author} {\bibfnamefont {B.}~\bibnamefont {Field}},
  \bibinfo {author} {\bibfnamefont {D.}~\bibnamefont {Kumar}}, \bibinfo
  {author} {\bibfnamefont {D.}~\bibnamefont {Moreno~Cerrada}}, \bibinfo
  {author} {\bibfnamefont {O.}~\bibnamefont {Stetsovych}}, \bibinfo {author}
  {\bibfnamefont {J.}~\bibnamefont {Ceddia}}, \bibinfo {author} {\bibfnamefont
  {A.~P.}\ \bibnamefont {Solé}}, \bibinfo {author} {\bibfnamefont
  {A.}~\bibnamefont {Domínguez-Celorrio}}, \bibinfo {author} {\bibfnamefont
  {J.}~\bibnamefont {Hellerstedt}}, \bibinfo {author} {\bibfnamefont {S.~M.}\
  \bibnamefont {Griffin}}, \bibinfo {author} {\bibfnamefont {P.}~\bibnamefont
  {Jelínek}},\ and\ \bibinfo {author} {\bibfnamefont {A.}~\bibnamefont
  {Schiffrin}},\ }\bibfield  {title} {\bibinfo {title} {Atomic-scale control of
  substrate-spin coupling via vertical manipulation of a {2D} metal-organic
  framework},\ }\href {https://doi.org/10.1002/smll.75928} {\bibfield
  {journal} {\bibinfo  {journal} {Small}\ }\textbf {\bibinfo {volume} {22}},\
  \bibinfo {pages} {e75928} (\bibinfo {year} {2026})}\BibitemShut {NoStop}%
\bibitem [{\citenamefont {Nuss}\ \emph {et~al.}(2014)\citenamefont {Nuss},
  \citenamefont {von~der Linden},\ and\ \citenamefont
  {Arrigoni}}]{PhysRevB.89.155139}%
  \BibitemOpen
  \bibfield  {author} {\bibinfo {author} {\bibfnamefont {M.}~\bibnamefont
  {Nuss}}, \bibinfo {author} {\bibfnamefont {W.}~\bibnamefont {von~der
  Linden}},\ and\ \bibinfo {author} {\bibfnamefont {E.}~\bibnamefont
  {Arrigoni}},\ }\bibfield  {title} {\bibinfo {title} {Effects of electronic
  correlations and magnetic field on a molecular ring out of equilibrium},\
  }\href {https://doi.org/10.1103/PhysRevB.89.155139} {\bibfield  {journal}
  {\bibinfo  {journal} {Phys. Rev. B}\ }\textbf {\bibinfo {volume} {89}},\
  \bibinfo {pages} {155139} (\bibinfo {year} {2014})}\BibitemShut {NoStop}%
\bibitem [{\citenamefont {Derry}\ \emph {et~al.}(2015)\citenamefont {Derry},
  \citenamefont {Kern},\ and\ \citenamefont {Worth}}]{Recommended}%
  \BibitemOpen
  \bibfield  {author} {\bibinfo {author} {\bibfnamefont {G.~N.}\ \bibnamefont
  {Derry}}, \bibinfo {author} {\bibfnamefont {M.~E.}\ \bibnamefont {Kern}},\
  and\ \bibinfo {author} {\bibfnamefont {E.~H.}\ \bibnamefont {Worth}},\
  }\bibfield  {title} {\bibinfo {title} {Recommended values of clean metal
  surface work functions},\ }\href {https://doi.org/10.1116/1.4934685}
  {\bibfield  {journal} {\bibinfo  {journal} {J. Vac. Sci. Technol., A}\
  }\textbf {\bibinfo {volume} {33}},\ \bibinfo {pages} {060801} (\bibinfo
  {year} {2015})}\BibitemShut {NoStop}%
\bibitem [{ph-()}]{ph-splitting}%
  \BibitemOpen
  \href@noop {} {\bibinfo {title} {{For the adopted coupling strength
  $g_\mathrm{ph}=0.02~\mathrm{ps}^{-1}$~\cite{Chen2026OAM}, the s--ph-induced
  spin splitting at $L_\mathrm{ph}=\hbar$ is
  $2g_\mathrm{ph}L_\mathrm{ph}\simeq26.3~\mu\mathrm{eV}$.}}}\BibitemShut
  {Stop}%
\bibitem [{\citenamefont {Han}\ \emph {et~al.}(2026)\citenamefont {Han},
  \citenamefont {Yang}, \citenamefont {Sun}, \citenamefont {Zhang},
  \citenamefont {Mai}, \citenamefont {Xu}, \citenamefont {Jouneghaninaseri},
  \citenamefont {Jiang}, \citenamefont {Rao}, \citenamefont {Xia},
  \citenamefont {Sun}, \citenamefont {Liu},\ and\ \citenamefont
  {Li}}]{han2026coupled}%
  \BibitemOpen
  \bibfield  {author} {\bibinfo {author} {\bibfnamefont {X.-B.}\ \bibnamefont
  {Han}}, \bibinfo {author} {\bibfnamefont {C.}~\bibnamefont {Yang}}, \bibinfo
  {author} {\bibfnamefont {R.}~\bibnamefont {Sun}}, \bibinfo {author}
  {\bibfnamefont {X.}~\bibnamefont {Zhang}}, \bibinfo {author} {\bibfnamefont
  {T.}~\bibnamefont {Mai}}, \bibinfo {author} {\bibfnamefont {Z.}~\bibnamefont
  {Xu}}, \bibinfo {author} {\bibfnamefont {A.}~\bibnamefont
  {Jouneghaninaseri}}, \bibinfo {author} {\bibfnamefont {X.}~\bibnamefont
  {Jiang}}, \bibinfo {author} {\bibfnamefont {R.}~\bibnamefont {Rao}}, \bibinfo
  {author} {\bibfnamefont {Y.}~\bibnamefont {Xia}}, \bibinfo {author}
  {\bibfnamefont {D.}~\bibnamefont {Sun}}, \bibinfo {author} {\bibfnamefont
  {J.}~\bibnamefont {Liu}},\ and\ \bibinfo {author} {\bibfnamefont
  {X.}~\bibnamefont {Li}},\ }\bibfield  {title} {\bibinfo {title} {Coupled
  ferroelectricity and phonon chirality},\ }\href
  {https://doi.org/10.1038/s41467-026-73317-4} {\bibfield  {journal} {\bibinfo
  {journal} {Nat. Commun.}\ }\textbf {\bibinfo {volume} {17}},\ \bibinfo
  {pages} {7836} (\bibinfo {year} {2026})}\BibitemShut {NoStop}%
\bibitem [{\citenamefont {Grimes}\ \emph {et~al.}(2026)\citenamefont {Grimes},
  \citenamefont {Allington}, \citenamefont {Ueda}, \citenamefont {Romao},
  \citenamefont {Kummer}, \citenamefont {Kaur}, \citenamefont {Wang},
  \citenamefont {Chang}, \citenamefont {Yang}, \citenamefont {Huang},\ and\
  \citenamefont {Staub}}]{grimes2026electric}%
  \BibitemOpen
  \bibfield  {author} {\bibinfo {author} {\bibfnamefont {M.}~\bibnamefont
  {Grimes}}, \bibinfo {author} {\bibfnamefont {C.~J.}\ \bibnamefont
  {Allington}}, \bibinfo {author} {\bibfnamefont {H.}~\bibnamefont {Ueda}},
  \bibinfo {author} {\bibfnamefont {C.~P.}\ \bibnamefont {Romao}}, \bibinfo
  {author} {\bibfnamefont {K.}~\bibnamefont {Kummer}}, \bibinfo {author}
  {\bibfnamefont {P.}~\bibnamefont {Kaur}}, \bibinfo {author} {\bibfnamefont
  {L.-S.}\ \bibnamefont {Wang}}, \bibinfo {author} {\bibfnamefont {Y.-W.}\
  \bibnamefont {Chang}}, \bibinfo {author} {\bibfnamefont {J.-C.}\ \bibnamefont
  {Yang}}, \bibinfo {author} {\bibfnamefont {S.-W.}\ \bibnamefont {Huang}},\
  and\ \bibinfo {author} {\bibfnamefont {U.}~\bibnamefont {Staub}},\ }\bibfield
   {title} {\bibinfo {title} {Electric field switching of chiral phonons},\
  }\href {https://arxiv.org/abs/2603.06144} {\bibfield  {journal} {\bibinfo
  {journal} {arXiv:2603.06144}\ } (\bibinfo {year} {2026})}\BibitemShut
  {NoStop}%
\bibitem [{\citenamefont {Yao}\ and\ \citenamefont
  {Tang}(2026)}]{yao2026chirality}%
  \BibitemOpen
  \bibfield  {author} {\bibinfo {author} {\bibfnamefont {D.}~\bibnamefont
  {Yao}}\ and\ \bibinfo {author} {\bibfnamefont {P.}~\bibnamefont {Tang}},\
  }\bibfield  {title} {\bibinfo {title} {Chirality-selective phonon pumping by
  ferroelectric dynamics},\ }\href {https://arxiv.org/abs/2608.25684}
  {\bibfield  {journal} {\bibinfo  {journal} {arXiv:2608.25684}\ } (\bibinfo
  {year} {2026})}\BibitemShut {NoStop}%
\end{thebibliography}
%

\end{document}